\documentclass[superscriptaddress, nofootinbib, amsfonts, amsmath, amssymb, aps, prd, notitlepage, floatfix]{revtex4-2}
\usepackage[colorlinks=true, linkcolor=blue, citecolor=blue, urlcolor=blue]{hyperref}
\usepackage{xcolor}
\usepackage{graphicx}
\usepackage{subfigure}
\usepackage{multirow}
\usepackage{slashed}
\usepackage{lineno}
\usepackage[percent]{overpic}
\usepackage{ulem}
\allowdisplaybreaks

\newcommand{\na}{\notag\\}

\begin{document}

\title{One-loop matching of Coulomb-gauge quasi-generalized parton distributions}

\author{Wei-Yang Liu}
\email{wyl@jlab.org}
\affiliation{Center for Nuclear Theory, Department of Physics and Astronomy, Stony Brook University, Stony Brook, New York 11794-3800, USA}
\affiliation{Theory Center, Jefferson Lab, Newport News, VA 23606, USA} 

\author{Swagato~Mukherjee}
\affiliation{Physics Division, Brookhaven National Laboratory, Upton, New York 11973, USA}

\author{Fei~Yao}
\email{fyao@bnl.gov}
\affiliation{Physics Division, Brookhaven National Laboratory, Upton, New York 11973, USA}

\author{Yong Zhao}
\affiliation{Physics Division, Argonne National Laboratory, Lemont, Illinois 60439, USA}

\begin{abstract}
We formulate flavor-nonsinglet quasi generalized parton distributions (GPDs) using equal-time Coulomb-gauge correlators and determine their one-loop matching {to the light-cone GPDs} for the unpolarized, helicity, and transversity channels within large-momentum effective theory. In the forward and crossed limits, the off-forward matching kernels reduce to {those} for the Coulomb-gauge quasi parton distribution function and {meson} distribution amplitude, respectively. Complementing the momentum-space results, {our} direct calculation in coordinate space reveals a nontrivial dependence of the Coulomb-gauge matching kernels on the partonic longitudinal momentum, in addition to the short-distance separation. 
These results provide the theoretical foundation for lattice QCD calculations of GPDs using the Coulomb-gauge approach.
\end{abstract}

\date{December 14, 2026}
\maketitle

\section{Introduction}
\label{sec:intro}

Generalized parton distributions (GPDs) provide a unified description of the longitudinal momentum and spatial structure of hadrons~\cite{Muller:1994ses,Ji:1996ek}. 
They reduce to ordinary parton distribution functions (PDFs) in the forward limit, while their Mellin moments are polynomials in the skewness whose coefficients are generalized form factors, including electromagnetic and energy-momentum-tensor form factors~\cite{Ji:1996ek,Ji:1998pc,Polyakov:2002yz,Diehl:2003ny,Belitsky:2005qn}.
In particular, the second moment enters Ji's sum rule for the quark total angular momentum~\cite{Ji:1996ek}, while at zero skewness the impact-parameter representation provides a transverse spatial image of partons carrying a given longitudinal momentum fraction~\cite{Burkardt:2000za,Burkardt:2002hr,Diehl:2002he}. Experimentally, GPDs are accessed through hard exclusive %
{processes} such as deeply virtual Compton scattering (DVCS)~\cite{Ji:1996ek,Ji:1996nm} and deeply virtual meson production (DVMP)~\cite{Radyushkin:1996nd,Collins:1996fb}. Existing measurements have placed important constraints on nucleon GPDs~\cite{HERMES:2001bob,CLAS:2001wjj,CLAS:2022syx,JeffersonLabHallA:2015dwe,H1:2005gdw,ZEUS:2003pwh,COMPASS:2018pup}, and recent global analyses have begun to combine these data with constraints from PDFs, form factors, and lattice QCD~\cite{Kumericki:2009uq,Kumericki:2016ehc,Guo:2023ahv,Guo:2025muf}. Nevertheless, determining the full momentum-fraction dependence of GPDs remains challenging because of the inverse convolution problem~\cite{ Bertone:2021yyz,Moffat:2023svr}.  
First-principles lattice QCD calculations therefore provide important complementary information for determining GPDs and for interpreting measurements at current and future facilities~\cite{Guo:2026swz}.

Traditionally, lattice calculations of GPDs have focused on the lowest few Mellin moments obtained from local twist-two operators~\cite{Hagler:2003jd,LHPC:2007blg,Alexandrou:2011nr,Constantinou:2020hdm}. Access to higher moments is complicated by power-divergent operator mixing induced by the reduced rotational symmetry of the lattice~\cite{Gockeler:1996hg,Davoudi:2012ya}, while light-cone correlations cannot be evaluated directly in Euclidean space. These limitations motivate the use of equal-time nonlocal correlators. In large-momentum effective theory (LaMET)~\cite{Ji:2013dva, Ji:2014gla,Ji:2020ect}, {quasi parton distributions defined from} spatial correlators evaluated in boosted hadron states are matched onto the corresponding light-cone distributions. The same correlators at short spatial separations form the basis of short-distance factorization (SDF) approaches~\cite{Radyushkin:2017cyf,Radyushkin:2019owq}. These methods have enabled increasingly detailed lattice studies of pion and nucleon GPDs, including calculations at nonzero skewness and in different momentum-transfer frames~\cite{Chen:2019lcm,Lin:2020rxa,Alexandrou:2020zbe,Lin:2021brq,Alexandrou:2021bbo,Alexandrou:2022dtc,Bhattacharya:2022aob,Lin:2023gxz,Bhattacharya:2023jsc,Holligan:2024um,Bhattacharya:2024qpp,Ding:2024saz,Bhattacharya:2025yba,Chu:2025jcm,Dutrieux:2026grg}.

Most existing lattice calculations of GPDs {with LaMET and SDF} employ gauge-invariant operators containing a straight spatial Wilson line. Their perturbative matching is well established in the forward quasi-PDF and crossed quasi-DA limits~\cite{Xiong:2013bka,Izubuchi:2018srq,Liu:2018tox,Wang:2019tgg,Li:2020xml,Chen:2020ody,Ji:2025mvk}, and the one-loop matching for {off-forward} quasi-GPDs has been derived in several schemes and kinematic settings~\cite{Ji:2015qla,Xiong:2015nua,Liu:2019urm,Ma:2022ggj,Yao:2022vtp}. At leading power, the matching coefficient is independent of the invariant momentum transfer $t$~\cite{Liu:2019urm}. The spatial Wilson line introduces a linear ultraviolet divergence associated with the self-energy of the link, whose removal requires a dedicated renormalization prescription~\cite{Ji:2017oey,Ishikawa:2017faj,Green:2017xeu}.  

An alternative is to fix to Coulomb gauge and construct equal-time quark or gluon correlators without an explicit spatial Wilson line~\cite{Gao:2023lny,Zhao:2023ptv}. Compared with conventional Wilson-line correlators, this construction avoids the linear power divergence~\cite{Gao:2023lny,Zhang:2024omt}, improves statistical precision at large separations, and permits more flexible choices of off-axis separations and momenta~\cite{Gao:2023lny}. For forward distributions, Coulomb-gauge {quasi-PDFs} have been shown to satisfy LaMET factorization at one loop and have produced lattice results consistent with conventional gauge-invariant quasi-PDF calculations~\cite{Gao:2023lny}. {Recently, this method has been used to compute the proton unpolarized quark PDF and found 1$\sigma$ agreement with global analyses~\cite{Gao:2026hix,Gao:2026jkl}.} {The Coulomb-gauge correlators} have also been proposed for transverse-momentum-dependent distributions~\cite{Zhao:2023ptv} {with lattice applications~\cite{Bollweg:2024zet,Bollweg:2025iol,Bollweg:2025ecn,Gao:2026xxh}}. It is therefore natural to extend the Coulomb-gauge approach to off-forward matrix elements, i.e., the quasi-GPDs. While the momentum-space matching is understood in the forward case, its generalization to {off-forward} kinematics remains to be established, including its infrared consistency and its reduction to the known PDF and DA limits.

In this work, we derive the one-loop LaMET matching coefficients for flavor-nonsinglet Coulomb-gauge quasi-GPDs in general {off-forward} kinematics for the vector, axial-vector, and tensor Dirac structures. We verify that the Coulomb-gauge quasi-GPDs reproduce the infrared structure of the corresponding light-cone GPDs and show that the resulting {off-forward} kernels reduce to the known Coulomb-gauge quasi-PDF and quasi-DA matching coefficients in the forward and crossed limits, respectively. We also derive the matching coefficient independently in coordinate space. Unlike the conventional Wilson-line case, the Coulomb-gauge coordinate-space kernel retains explicit dependence on the partonic longitudinal momentum {$p_z$} {in addition to the short-distance separation $z$}. 

The rest of this paper is organized as follows. In Sec.~\ref{sec:cg_quasi_gpd_factorization} we define the Coulomb-gauge quasi-GPD and present the corresponding LaMET factorization formula. In Sec.~\ref{sec:oneloop_mom} we calculate the light-cone and Coulomb-gauge quasi-GPD matrix elements at one loop, derive the momentum-space matching coefficient, and discuss its PDF and DA limits. In Sec.~\ref{sec:coordinate} we derive the coordinate-space matching coefficient and discuss its forward and crossed limits. We summarize our results in Sec.~\ref{sec:summary}.
 
\section{Coulomb-gauge {quasi-GPD} and factorization}
\label{sec:cg_quasi_gpd_factorization}

This section sets up the operator definitions and factorization framework used throughout the paper. We first introduce the standard light-cone GPD correlators and the corresponding {off-forward} kinematics, and then define the Coulomb-gauge equal-time correlators from which the quasi-GPDs are constructed. Finally, we present the momentum-space and coordinate-space factorization formulas that relate the Coulomb-gauge observables to the corresponding light-cone distributions.

\subsection{Light-cone GPDs and kinematics}

We begin with the standard light-cone quark GPDs. For a spin-$\frac12$ target, the gauge-invariant light-cone quark operator is defined as \footnote{Throughout this work, uppercase symbols such as $F$ and $H$
denote hadronic quantities relevant for lattice calculations, while the
corresponding lowercase symbols $f$ and $h$ denote partonic quantities
evaluated perturbatively for the matching calculation.}
\begin{equation}
O_\Gamma(\lambda n_-)
=
\bar\psi\!\left(-\frac{\lambda n_-}{2}\right)
\Gamma
W_{n_-}\!\left(-\frac{\lambda n_-}{2},
                \frac{\lambda n_-}{2}\right)
\psi\!\left(\frac{\lambda n_-}{2}\right),
\label{eq:lc_operator}
\end{equation}
where $n_-^\mu=(1,0,0,-1)/\sqrt{2}$ is a lightlike vector,
and $W_{n_-}$ denotes the Wilson line along this direction. The corresponding off-forward light-cone correlator is
\begin{equation}
F_\Gamma(x,\xi,t)
=
\frac12
\int\frac{d\lambda}{2\pi}\,
e^{ixP^+\lambda}
\langle P_2,S_2|
O_\Gamma(\lambda n_-)
|P_1,S_1\rangle .
\label{eq:lc_correlator}
\end{equation}
The choice of the Dirac matrix $\Gamma$ specifies the polarization channel. The vector, axial-vector, and tensor projections of Eq.~\eqref{eq:lc_correlator} define the unpolarized, helicity, and transversity quark GPDs, respectively.

For the vector channel, $\Gamma=\gamma^+$, the correlator is parametrized in terms of the two unpolarized quark GPDs $H_q$ and $E_q$,
\begin{align}
F_{\gamma^+}
&=
\frac{1}{2P^+}
\bar u(P_2,S_2)
\left[
\gamma^+ H_q(x,\xi,t)
+
\frac{i\sigma^{+\mu}\Delta_\mu}{2M}
E_q(x,\xi,t)
\right]
u(P_1,S_1).
\label{eq:lc_gpd_vector}
\end{align}
For the axial-vector channel, $\Gamma=\gamma^+\gamma_5$, the helicity GPDs are denoted by $\widetilde H_q$ and $\widetilde E_q$. For the tensor channel,
$\Gamma=i\sigma^{+j}$, the leading-twist decomposition contains $H_{Tq}$, $\widetilde H_{Tq}$, $E_{Tq}$, and $\widetilde E_{Tq}$. Their explicit definitions follow the standard conventions and can be found, for example, in Ref.~\cite{Diehl:2003ny}.

The initial- and final-state hadron momenta are denoted by $P_1^\mu$ and $P_2^\mu$. We define
\begin{equation}
P^\mu=\frac{P_1^\mu+P_2^\mu}{2},
\qquad
\Delta^\mu=P_2^\mu-P_1^\mu,
\qquad
t=\Delta^2 .
\label{eq:gpd_kinematics}
\end{equation}
The light-cone skewness parameter is
\begin{equation}
\xi=-\frac{\Delta^+}{2P^+},
\label{eq:xi_def}
\end{equation}
so that
\begin{equation}
P_1^+=(1+\xi)P^+,
\qquad
P_2^+=(1-\xi)P^+ .
\label{eq:external_plus_momenta}
\end{equation}
If $p_1^\mu$ and $p_2^\mu$ denote the active parton momenta before and after the momentum transfer, their longitudinal components are written as
\begin{equation}
p_1^+=(x+\xi)P^+,
\qquad
p_2^+=(x-\xi)P^+ .
\label{eq:partonic_momenta_lc}
\end{equation}
Thus capital momenta $P_1$ and $P_2$ are used for the external hadron states, while lowercase momenta $p_1$ and $p_2$ are reserved for the partonic states used in the perturbative matching calculation.

\subsection{Coulomb-gauge {quasi-GPD}}

We now introduce the corresponding equal-time {quasi-GPD} in Coulomb gauge. After imposing the gauge condition $\boldsymbol{\nabla}\!\cdot\!\mathbf A=0$ on each time slice, we define the quark bilinear with arbitrary spatial endpoints $z_1$ and $z_2$ as
\begin{equation}
\widetilde O_\Gamma(z_1,z_2)
=
\bar\psi(z_2)\Gamma\psi(z_1)
\big|_{\boldsymbol{\nabla}\cdot\mathbf A=0}.
\label{eq:cg_quasi_operator}
\end{equation}
The endpoints are taken at equal time and separated along the spatial $z$ direction. Unlike the conventional gauge-invariant quasi-GPD operator, Eq.~\eqref{eq:cg_quasi_operator} contains no straight spatial Wilson line. After gauge fixing, the remaining gauge freedom on a fixed time slice is spatially independent, so the equal-time color-singlet
bilocal operator is a well-defined gauge-fixed observable.

The corresponding hadronic matrix element is
\begin{equation}
\widetilde H_\Gamma(z_1,z_2;P_1,P_2)
=
\frac12
\langle P_2,S_2|
\widetilde O_\Gamma(z_1,z_2)
|P_1,S_1\rangle .
\label{eq:coord_quasi_gpd_me}
\end{equation}
This coordinate-space matrix element will also be used directly in the coordinate-space matching discussed below.

The momentum-space Coulomb-gauge quasi-GPD is obtained by choosing symmetric endpoints,
\begin{equation}
z_1=\frac{z}{2},
\qquad
z_2=-\frac{z}{2},
\qquad
z^\mu=(0,0,0,z),
\label{eq:symmetric_endpoints}
\end{equation}
and Fourier transforming with respect to the spatial separation $z$:
\begin{align}
\widetilde F_\Gamma(y,\xi_z,t,P_z)
&=
\int\frac{dz}{2\pi}\,
e^{-iyP_z z}\,
\widetilde H_\Gamma
\left(
\frac{z}{2},-\frac{z}{2};P_1,P_2
\right)
\nonumber\\
&=
\frac12
\int\frac{dz}{2\pi}\,
e^{-iyP_z z}
\langle P_2,S_2|
\widetilde O_\Gamma
\left(
\frac{z}{2},-\frac{z}{2}
\right)
|P_1,S_1\rangle .
\label{eq:cg_quasi_correlator}
\end{align}
The quasi skewness parameter is defined by
\begin{equation}
\xi_z=-\frac{\Delta^z}{2P_z}.
\label{eq:xiz_def}
\end{equation}

The use of the no-link Coulomb-gauge operator does not modify the definition of the light-cone GPD, which remains the standard gauge-invariant distribution defined in Eq.~\eqref{eq:lc_correlator}. The difference between the equal-time Coulomb-gauge {quasi-GPD} and the light-cone {GPD} is encoded in the perturbative matching coefficient.

The choices
\begin{equation}
\Gamma=\gamma^z\ {\rm or}\ \gamma^t,
\qquad
\Gamma=\gamma^z\gamma_5\ {\rm or}\ \gamma^t\gamma_5,
\qquad
\Gamma=i\sigma^{zj}\ {\rm or}\ i\sigma^{tj},
\end{equation}
correspond to the unpolarized, helicity, and transversity channels, respectively. In this work, we use naive dimensional regularization (NDR) with an anticommuting
$\gamma_5$~\cite{Buras:1989xd}. At one loop, the matching
coefficients for $\gamma^t\gamma_5$ and $\gamma^z\gamma_5$ are identical to those for $\gamma^t$ and $\gamma^z$, respectively.

For notational convenience, we group the Dirac structures according to
\begin{equation}
\Gamma_z=\{\gamma^z,\gamma^z\gamma_5\},
\qquad
\Gamma_t=\{\gamma^t,\gamma^t\gamma_5\},
\qquad
\Gamma_\perp=\{i\sigma^{zj}, i\sigma^{tj}\},
\end{equation}
and denote the corresponding matching coefficients by
$C_{\Gamma_z}$, $C_{\Gamma_t}$, and $C_{\Gamma_\perp}$.

\subsection{Factorization}\label{sec:factorization}

The Coulomb-gauge {quasi-GPD} can be related to the
corresponding light-cone {GPD} either after Fourier transformation in momentum space or directly in coordinate space. We introduce both representations here and compute their one-loop matching coefficients in Secs.~\ref{sec:oneloop_mom} and~\ref{sec:coordinate}, respectively.

\subsubsection{Momentum-space representation.}

At large hadron momentum, the Coulomb-gauge quasi-GPD admits the LaMET factorization formula~\cite{Ji:2015qla, Liu:2019urm}
\begin{align}
\widetilde F_\Gamma(y,\xi,t,P_z)
&=
\int_{-1}^{1}dx\,
\mathbb C_\Gamma
\left(
x,y,\xi;\frac{P_z}{\mu}
\right)
F_\Gamma(x,\xi,t,\mu)
+
\mathcal O\!\left(
\frac{\Lambda_{\rm QCD}^2}{P_z^2},
\frac{M^2}{P_z^2},
\frac{|t|}{P_z^2}
\right).
\label{eq:cg_lamet_factorization}
\end{align}
For the {off-forward} partonic matching calculation it is convenient to
introduce
\begin{equation}
x_1=x+\xi,
\qquad
x_2=x-\xi,
\qquad
y_1=y+\xi,
\qquad
y_2=y-\xi .
\label{eq:factorization_shifted_vars}
\end{equation}
The variables $x_{1,2}$ and $y_{1,2}$ represent the longitudinal
momentum fractions associated with the two external parton lines before and after the momentum transfer. In the forward limit $\xi\to0$, they reduce to the usual PDF momentum fractions.

The power corrections proportional to $M^2/P_z^2$ and $|t|/P_z^2$
arise from the finite hadron mass and off-forward momentum transfer, respectively. At leading power, the short-distance matching coefficient is independent of the invariant momentum transfer $t$, so all $t$ dependence resides in the light-cone GPD and in power-suppressed corrections.

The matching coefficient in
Eq.~\eqref{eq:cg_lamet_factorization} is determined by the
short-distance structure of the {quasi-GPD} operator and therefore
depends on the Dirac channel, but not on the particular Lorentz
decomposition of the hadronic matrix element. Consequently, all GPDs
associated with the same Dirac channel share the same perturbative
kernel~\cite{Ji:2015qla,Liu:2019urm,Ma:2022ggj,Yao:2022vtp}.

\subsubsection{Coordinate-space representation.}

The same equal-time matrix element can instead be matched directly in coordinate space. Defining
\begin{equation}
z_{12}=z_1-z_2,
\label{eq:z12_def}
\end{equation}
we write the leading-power factorization for the Coulomb-gauge correlator as follows, using the coordinate-space representation of nonforward correlators in Ref.~\cite{Yao:2022vtp}:
\begin{align}
\widetilde H_\Gamma(z_1,z_2;P_1,P_2)
&= P_z
\int_{-1}^{1} dx\,
F_\Gamma(x,\xi,t,\mu)
\int_0^1 d\alpha
\int_0^{1-\alpha} d\beta
C_\Gamma\!\left(
\alpha,\beta,z_{12}^{\,2}\mu^2;
\rho_1, \rho_2
\right) 
e^{iP_z\left(
x_1 z_{12}^{\alpha}
-x_2 z_{21}^{\beta}
\right)}
+\text{p.c.},
\label{eq:coord_gpd_matching}
\end{align}
where
\begin{equation} 
\qquad
z_{12}^{\alpha}=(1-\alpha)z_1+\alpha z_2,
\qquad
z_{21}^{\beta}=(1-\beta)z_2+\beta z_1. \label{eq:shift_coordinate}
\end{equation}
The exponential factor arises from the Fourier representation of
the light-cone correlator at the shifted coordinates. In the collinear kinematics considered here, the squared spatial separation $z_{12}^{\,2}$ and the squared partonic momentum
$p_{iz}^{\,2}$ appear separately in the calculation. In the final coefficient, the additional momentum dependence shows up in the combination
\begin{equation}
 \rho_i^2\equiv z_{12}^{\,2}p_{iz}^{\,2},
 \qquad
 \rho_i=|z_{12}p_{iz}|,
 \qquad i=1,2.
 \label{eq:rho_def}
\end{equation}
For general spatial directions, this product can be generalized to $\boldsymbol z_{12}^{\,2}\boldsymbol p_i^{\,2}$, where $\boldsymbol z_{12}$ and $\boldsymbol p_i$ are the spatial components of $z_{12}^\mu$ and $p_i^\mu$, respectively. This dependence is discussed in Sec.~\ref{sec:coordinate}.

Equations~\eqref{eq:cg_lamet_factorization} and~\eqref{eq:coord_gpd_matching} provide the momentum-space and
coordinate-space representations of the same Coulomb-gauge {quasi-GPD}. The corresponding one-loop coefficients are derived in Secs.~\ref{sec:oneloop_mom} and~\ref{sec:coordinate}, respectively.

\section{One-loop calculation in momentum space}
\label{sec:oneloop_mom}

The matching coefficient is extracted by replacing the external hadron states with on-shell quark states.  We denote the incoming and outgoing parton momenta by \(p_1\) and \(p_2\), with longitudinal fractions \(x_1=x+\xi\) and \(x_2=x-\xi\).  The same partonic external states are used for the Coulomb-gauge quasi operator and for the corresponding light-cone operator.  This setup isolates the {ultraviolet} difference between the two operators while keeping their infrared behavior identical.

\begin{figure}[t]
\centering
\includegraphics{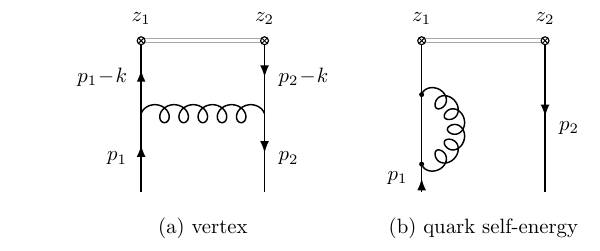}
\caption{One-loop corrections to the Coulomb-gauge bilocal quark operator: the vertex (ladder) diagram (a) and the external-leg quark self-energy (b).  The quark line runs up the left leg with momentum $p_1$, through the operator, and down the right leg with momentum $p_2$; $k$ is the gluon momentum.  The crossed circles are the operator endpoints $z_1$ and $z_2$, and the gray double line marks where the spatial Wilson line of the conventional gauge-invariant operator would sit.  The self-energy on the outgoing leg is not shown separately.}
\label{fig:oneloop_diagrams}
\end{figure}

To avoid confusion with the hadronic GPD \(F_\Gamma\), we denote the partonic matrix elements by \(\tilde f_\Gamma\) for the Coulomb-gauge quasi operator and by \(f_\Gamma\) for the light-cone operator.  At one loop, the Coulomb-gauge quasi matrix element receives the quark-line vertex correction to the bilocal operator, which we also refer to as the ladder diagram, and the self-energy corrections on the external quark legs. Since the operator in Eq.~\eqref{eq:cg_quasi_operator} contains no spatial Wilson line, the Wilson-line sail and Wilson-line self-energy diagrams present for the standard gauge-invariant quasi-GPD operator are absent; the remaining one-loop diagrams are shown in Fig.~\ref{fig:oneloop_diagrams}.  This changes the ultraviolet part of the quasi matrix element, while the infrared singularities must match those of the light-cone matrix element and cancel in the matching coefficient.

At tree level, the normalized quasi and light-cone partonic
distributions are
\begin{equation}
\widetilde f_{\Gamma}^{(0)}(y)
=
f_{\Gamma}^{(0)}(y)
=
\delta(1-y),
\label{eq:tree_level_partonic_me}
\end{equation}
where $y$ is the Fourier momentum fraction with respect to the average momentum $p_z$ of the external quark states. In the following one-loop calculation, we use $xP_z$ for the average external quark momentum and $yP_z$ for the Fourier momentum {that is conjugate to $z_{12}$}.

With consistent projection and normalization of the quasi and light-cone partonic matrix elements, the matching coefficient through one loop takes the form
\begin{equation}
\mathbb C_\Gamma(x, y, \xi; P_z/\mu)
=
\delta(x-y)
+
\,
\mathbb C_\Gamma^{(1)}(x, y, \xi;P_z/\mu).
\end{equation} 
\subsection{One-loop quasi matrix element} \label{sec:oneloop_me}

We first discuss the vertex correction to the Coulomb-gauge quasi operator.  It is evaluated with the Coulomb-gauge gluon propagator.  For a generic Dirac projection \(\Gamma\), the one-loop ladder contribution to the partonic matrix element can be written as
\begin{align}
\tilde f_{\Gamma}^{(1)}\bigg{|}_{{\rm ladder}}
&=
i g^2 C_F{\frac12}
\int\frac{d^d k}{(2\pi)^d}
\frac{
\bar u(p_2)
\gamma^\mu(\slashed p_2-\slashed k)\,\Gamma\,
(\slashed p_1-\slashed k)\gamma^\nu
u(p_1)
}{
(p_2-k)^2\,k^2\,(p_1-k)^2
}
\,{\cal G}_{\mu\nu}(k)\,
\delta\!\left[(x_1-y_1)P_z-k^z\right],
\label{eq:ladder_integral_general}
\end{align}
where \(d=4-2\epsilon\), and the numerator structure of the Coulomb-gauge gluon propagator is  
\begin{equation}
{\cal G}_{\mu\nu}(k)
=
-g_{\mu\nu}
+
\frac{
(n\cdot k)(k_\mu n_\nu+k_\nu n_\mu)-k_\mu k_\nu
}{
-k^2+n^2(n\cdot k)^2
}.
\label{eq:coulomb_gauge_numerator}
\end{equation}
where $n_\mu=(1,0,0,0)$ is the temporal unit vector. The delta function follows from the Fourier transform over the spatial separation \(z\) in the quasi-GPD definition.  It fixes the longitudinal loop momentum, \(k^z=(x_1-y_1)P_z\), and therefore implements the momentum fraction flowing through the nonlocal operator.

It is useful to separate the ladder contribution according to the three tensor structures in the Coulomb-gauge gluon propagator,
\begin{equation}
\tilde f_{\Gamma}^{(1)}\bigg{|}_{{\rm ladder}}
=
I_1^{\Gamma}
+
I_2%
+
I_3,%
\label{eq:I123_decomposition}
\end{equation}
where \(I_1^\Gamma\) denotes the contribution from the \(-g_{\mu\nu}\) term, \(I_2%
\) from the term proportional to \((n\cdot k)(k_\mu n_\nu+k_\nu n_\mu)\), and \(I_3%
\) from the \(k_\mu k_\nu\) term.   {This decomposition is convenient both technically and conceptually, since the three contributions can be evaluated separately. After the leading large-\(P_z\) projection, the dependence on the Dirac projection \(\Gamma\) is contained in \(I_1^\Gamma\), whereas \(I_2%
\) and \(I_3%
\)
 are identical for the unpolarized, helicity, and transversity channels. We therefore begin by discussing the channel-dependent contribution \(I_1^\Gamma\).} 

For the \(-g_{\mu\nu}\) part, the calculation is the same as the ordinary Feynman-gauge ladder contribution~\cite{Ma:2022ggj,Yao:2022vtp}. The only dependence on the Dirac projection comes from the \(d\)-dimensional Dirac algebra.  We define
\begin{equation}
L_{xy}
=
\ln\frac{4P_z^2(x_1-y_1)^2}{\mu^2},
\qquad
L_{y_i}
=
\ln\frac{4P_z^2y_i^2}{\mu^2},
\qquad i=1,2 .
\label{eq:L_def}
\end{equation}
At leading power, the contribution from the \(-g_{\mu\nu}\) term can then be written compactly as \footnote{We adopt the convention $a_s\equiv\alpha_s/(4\pi)$.}
\begin{align}
I_1^{\Gamma}
&=
2a_s C_F
\bigg[
\frac{|x_1-y_1|}{2x_1x_2}
\left(
L_{xy}+A_{1,\Gamma}
\right)
+
\frac{|y_2|}{2(x_2-x_1)x_2}
\left(
L_{y_2}+A_{1,\Gamma}
\right) 
+
\frac{|y_1|}{2(x_1-x_2)x_1}
\left(
L_{y_1}+A_{1,\Gamma}
\right)
\bigg],
\qquad \Gamma=\Gamma_t,\Gamma_z ,
\label{eq:I1_unpol_helicity}
\end{align}
with
\begin{equation}
A_{1, \Gamma_t}=-1,\qquad A_{1, \Gamma_z}=1 .
\label{eq:cGamma_def}
\end{equation}
For the transversity projection, the leading-power contribution from this Feynman-gauge-like part vanishes,
\begin{equation}
I_1^{\Gamma_\perp}=0 .
\label{eq:I1_transversity}
\end{equation}

The remaining contributions \(I_2 \) and \(I_3\) do not distinguish the vector, axial-vector, and tensor projections at leading power.  This property follows from the {Ward-Takahashi identity}: after the factors of \(k_\mu\) and \(n_\mu\) are contracted with the quark line, the leading-power contribution is proportional to the tree-level Dirac bilinear \(\bar u(p_2)\Gamma u(p_1)\), with a scalar coefficient independent of the specific projection.  Therefore, all channel dependence of the ladder diagram is contained in the Feynman-gauge-like contribution \(I_1^\Gamma\).

For the temporal correcting term that is proportional to \((n\cdot k)(k_\mu n_\nu+k_\nu n_\mu)\), the reduced integral is given in Appendix~\ref{app:i2_reduction}.  After performing the \(k^0\) integral, using the delta function to fix \(k^z\), and carrying out the remaining transverse integral, one obtains
\begin{align}
I_2
&=
2a_s C_F \left[ \frac{1}{2|x_1-y_1|} \frac{y_1}{x_1} L_{xy}+  \frac{|y_1|}{2(x_1-y_1) x_1} L_{y_1}    + \frac{x_1-3y_1}{2(x_1-y_1)}
\frac{\tan^{-1}\!\bigl(\sqrt{x_1(x_1-2 y_1)/y_1^2}\bigr)}{\sqrt{x_1(x_1-2y_1)}} +(x_1 \leftrightarrow x_2, \,y_1 \leftrightarrow y_2) \right].
\label{eq:I2_result}
\end{align}

The last contribution comes from the \(k_\mu k_\nu\) term in the Coulomb-gauge propagator.  As in the case of \(I_2\), its leading-power numerator is proportional to the tree-level Dirac bilinear and therefore does not distinguish the different operator projections.  The reduced result is particularly simple:
\begin{equation}
I_3
=
-2a_s C_F\,
\frac{1}{|x_1-y_1|}.
\label{eq:I3_result}
\end{equation}

\subsection{Matching coefficient}\label{mtch_cffs_mm}

The complete one-loop result of partonic spatial correlator $\tilde h_\Gamma$ is obtained by combining the vertex diagram in Sec.~\ref{sec:oneloop_me} with the quark self-energy contribution on the external legs, as illustrated in Fig.~\ref{fig:oneloop_diagrams}. The matching coefficient is then obtained by subtracting the corresponding light-cone partonic matrix element, which cancels the common infrared divergences, while the remaining ultraviolet poles are removed through renormalization. Since the self-energy diagram is proportional to the tree-level matrix element, they contribute only to the virtual part of the spatial correlator. The vertex contribution, on the other hand, develops a singularity at $x=y$, corresponding to the limit where the exchanged gluon carries zero longitudinal momentum. When combined with the quark self-energy contribution, the bare matrix element satisfies vector-current conservation in the local limit \(z\to0\), as demonstrated in Ref.~\cite{Izubuchi:2018srq}.

However, after renormalization in the \(\overline{\mathrm{MS}}\) scheme at finite \(z\), the spatial correlator contains a logarithmic short-distance dependence that becomes singular as \(z\to0\). In momentum space, this logarithm generates a slowly decaying \(1/|x|\) tail, making the zeroth moment divergent without an appropriate prescription. In the ratio scheme~\cite{Orginos:2017kos,Izubuchi:2018srq},
this short-distance logarithmic behavior is canceled by subtracting the zero-momentum contribution, thereby preserving the tree-level normalization of the zeroth moment.

To organize the complete matching coefficient as a distribution, we separate it into a plus-distribution part and a term associated with the zero-momentum matrix element. For $\Gamma=\Gamma_t$, the renormalized one-loop zero-momentum matrix element is given by~\cite{Gao:2023lny}
\begin{equation}
C_0(\mu^2z^2)
=
2a_s C_F\,\frac12
\left[
-\ln\left(
\frac{-\mu^2z^2}{4e^{-2\gamma_E}}
\right)+1
\right].
\label{eq:zero_momentum_matrix_element}
\end{equation} 
The zero-momentum contribution depends on the Dirac structure. For general $\Gamma$, we write the one-loop $\overline{\rm MS}$ matching coefficient as
\begin{align}
\mathbb{C}_\Gamma^{(1)}
\left(x,y,\xi;\frac{P_z}{\mu}\right)
&=
\mathbb{C}_{{\rm ratio},\Gamma}^{(1)}
\left(x,y,\xi;\frac{P_z}{\mu}\right)
+
c_\Gamma(x,y),
\label{eq:cg_matching_msbar_decomp}
\end{align}
where
{ 
\begin{align}
c_{\Gamma}(x,y)
= 2a_s C_FA_{2,\Gamma}\left[
\frac{1}{2|x-y|}
+\delta(x-y)
\left(
-\frac12 L_x+\frac12+\delta_{\Gamma,\Gamma_z}
-\int_0^x dy'\frac{1}{x-y'}
\right)\right],
\label{eq:zero_momentum_contribution}
\end{align}}
with
\begin{equation}
L_x=\ln\frac{4P_z^2x^2}{\mu^2}.
\end{equation}

The first term in Eq.~\eqref{eq:cg_matching_msbar_decomp} is the ratio-scheme contribution. {We note, however, that the ratio scheme is not well defined and does not admit a valid factorization in momentum space, since it cannot be perturbatively converted to the $\overline{\rm MS}$ scheme over the entire range of $z$ in coordinate space. Here we separate $\mathbb{C}_{{\rm ratio}}$, which is a plus function, from the remaining terms mainly for convenience in arrangement and consistency with Refs.~\cite{Izubuchi:2018srq,Yao:2022vtp}.} For compactness, we use the logarithms \(L_{x y}\) and \(L_{y_i}\) defined in Eq.~\eqref{eq:L_def}. The ratio contribution is given by
\begin{align}\label{eq:mom_gpd_ratio}
&\mathbb{C}^{(1)}_{{\rm ratio},\Gamma}\!\left(x, y, \xi; \frac{P_z}{\mu}\right)\notag\\[6pt]
&=2a_s C_F\bigg\{\left(A_{2,\Gamma} \frac{|x_1-y_1|}{4x_1 x_2} +\frac{1}{2|x_1-y_1|} \frac{y_1}{x_1}\right)L_{xy} +\left(A_{2,\Gamma} \frac{|y_1|}{2(x_1-x_2) x_1}+\frac{|y_1|}{2(x_1-y_1) x_1}\right)L_{y_1}  -\frac{3}{4|x_1-y_1|} \notag\\
& -A_{3,\Gamma} \left(\frac{|x_1-y_1|}{{  4\,}x_1 x_2}+\frac{|y_1|}{2(x_1-x_2) x_1}\right) + \frac{x_1-3y_1}{2(x_1-y_1)}
\frac{\tan^{-1}\!\bigl(\sqrt{x_1(x_1-2 y_1)/y_1^2}\bigr)}{\sqrt{x_1(x_1-2y_1)}} +(x_1 \leftrightarrow x_2, \,y_1 \leftrightarrow y_2)
\bigg\}_{+(y)}^{(-\infty,\infty)},
\end{align}
The coefficients \(A_{2,\Gamma}\) and \(A_{3,\Gamma}\) are
\begin{align}
&A_{2,\Gamma_t}=1,
\qquad
A_{2,\Gamma_z}=1,
\qquad
A_{2,\Gamma_\perp}=0,
\nonumber\\[6pt]
&A_{3, \Gamma_t}=1,
\qquad
A_{3,\Gamma_z}=-1,
\qquad
A_{3,\Gamma_\perp}=0 .
\label{eq:A12_values}
\end{align}
The plus function in Eq.~\eqref{eq:mom_gpd_ratio} acts on $x$, the variable integrated against the light-cone GPD.  It is defined by
\begin{equation}
\bigl[F(x)\bigr]_{+(x_0)}^{R}
=
F(x)
-
\delta(x-x_0)\int_R dx'\,F(x') ,
\label{eq:plus_definition}
\end{equation}
or equivalently, acting on a test function $g$,
\begin{equation}
\int_R dx\,
\bigl[F(x)\bigr]_{+(x_0)}^{R}\,
g(x)
=
\int_R dx\,
F(x)\,
\bigl[g(x)-g(x_0)\bigr],
\label{eq:plus_definition_test}
\end{equation}
where $x_0$ is the subtraction point and $R$ the region of the plus function in the integral.  The bracket integrates to zero over $R$,  
and the singularity at $x=y$ becomes integrable.  In Eq.~\eqref{eq:mom_gpd_ratio} the subtraction is at $x_0=y$ and $R$ is the whole real {axis}, in which case the superscript is dropped; elsewhere the region is displayed.  
The same notation is used for the coordinate-space kernels in Sec.~\ref{sec:coordinate}, with the subtraction at the endpoint of $[0,1]$. The same organization holds in the hybrid scheme~\cite{Ji:2020brr}.  The extra term that distinguishes the Coulomb-gauge no-link quasi observable from the ratio contribution is identical to the corresponding term in the PDF matching coefficient.  Hence the GPD-specific dependence is entirely contained in \(\mathbb{C}_{{\rm ratio},\Gamma}^{(1)}\).  The NLO matching coefficient in the hybrid scheme is
\begin{align}
\mathbb{C}_{\rm hyb.,\Gamma}^{(1)}
\left(
x, y, \xi;
z_s,\frac{P_z}{\mu}
\right)
&=
\mathbb{C}_{{\rm ratio},\Gamma}^{(1)}
\left(
x, y, \xi;\frac{P_z}{\mu}
\right)
-
2a_s C_F \,A_{2,\Gamma}
\left[
\frac{
{\rm Si}\!\left[(x-y)z_sP_z\right]
}{
\pi(x-y)
}
-
\frac{1}{2|x-y|}
\right]_{+(y)}^{(-\infty,\infty)} ,
\label{eq:cg_matching_hybrid}
\end{align}
where
\begin{equation}
{\rm Si}(\lambda)
=
\int_0^\lambda dt\,\frac{\sin t}{t}.
\end{equation}
The hybrid-scheme correction depends only on \(x-y\) and takes the same form in the PDF and DA limits.

\subsection{PDF and DA limits}
\label{sec:mom_pdf_da_limits}

The quasi-GPD matching kernel in the momentum space provides two important consistency checks through its reduction to the corresponding PDF and distribution amplitude (DA) matching kernels. The former follows from the forward limit, while the latter is obtained by crossing one of the external partonic lines. 

\subsubsection{Forward limit}

We first consider the forward limit, which id defined by
\begin{equation}
\xi\to0,\qquad
x_1=x_2=x,\qquad
y_1=y_2=y .
\label{eq:pdf_limit_vars}
\end{equation}
Equation~\eqref{eq:cg_lamet_factorization} then reduces to the quasi-PDF factorization formula given by
\begin{equation}
\widetilde Q_\Gamma(y,P_z,\mu)
=
\int_{-1}^{1}\frac{dx}{|x|}\,
\mathbb K_{\Gamma}\!\left(\frac{y}{x};\frac{xP_z}{\mu}\right)
Q_\Gamma(x,\mu)
+\mathrm{p.c.},
\label{eq:pdf_factorization}
\end{equation}
where $\widetilde Q_\Gamma$ is the Coulomb-gauge quasi-PDF, $Q_\Gamma$ the light-cone PDF, and $\mathbb K_{\Gamma}^{(0)}(u)=\delta(1-u)$ with the kernel depends on the two momentum fractions through the ratio
\begin{equation}
u=\frac{y}{x} .
\label{eq:u_def_pdf}
\end{equation}
Consistently,
\begin{equation}
\lim_{\xi\to0}
\mathbb C_\Gamma^{(1)}
\left(x, y, \xi;\frac{P_z}{\mu}\right)
=
\frac{1}{|x|}\,
\mathbb K_{\Gamma}^{(1)}
\left(\frac{y}{x};\frac{xP_z}{\mu}\right).
\label{eq:gpd_to_pdf_limit}
\end{equation}
Explicitly, the resulting forward matching coefficient takes the form
\begin{align}
\mathbb  K_{\Gamma}^{(1)}\!\left(u;\frac{xP_z}{\mu}\right)
=\,&\mathbb K^{(1) }_{\mathrm{ratio},\Gamma}\!\left(u;\frac{xP_z}{\mu}\right)
+2a_s C_FA_{2,\Gamma}\left[\frac{1}{2|1-u|}+\delta(1-u)
\left(
-\frac12 L_x+\frac12 +\delta_{\Gamma,\Gamma_z}
\!-\!\int_0^1 dy'\frac{1}{1-y'}
\right)\right],
\label{eq:pdf_kernel_decomp}
\end{align}
with
\begin{align}
\mathbb K^{(1)}_{\mathrm{ratio},\Gamma}\!\left(u;\frac{xP_z}{\mu}\right)&=
2a_s C_F  \left[
\frac{A_{2,\Gamma}(1-u)^2+2u}{1-u} \,L_x
+A_{3,\Gamma}(u-1)
\right]_{+(1)}^{[0,1]}\notag\\
&\quad+2a_s C_F  \bigg\{\frac{3u-1}{u-1} 
\frac{\tan^{-1}\!\bigl(\sqrt{1-2u}/|u|\bigr)}{\sqrt{1-2u}}-\frac{3}{2|1-u|}\notag\\
& 
+\frac{A_{2,\Gamma}(1-u)^2+2u}{1-u}\left[
\operatorname{sgn}(u)\ln|u|
+\operatorname{sgn}(1-u)\ln|1-u|
\right]+A_{2,\Gamma}\operatorname{sgn}(u)
\bigg\}_{+(1)}^{(-\infty,\infty)}.
\label{eq:pdf_ratio_limit}
\end{align}
This expression agrees with the Coulomb-gauge quasi-PDF matching coefficient given in Refs.~\cite{Gao:2023lny,Gao:2026hix}. This agreement provides a nontrivial consistency check for the {off-forward} kernel, as the terms involving $L_{y_i}$ and the arctangent contribution in Eq.~\eqref{eq:mom_gpd_ratio} must be combined from both external-leg attachments to recover the correct forward limit.  

\subsubsection{DA limit}

In the crossed kinematic region, the quasi-GPD kernel is reinterpreted as the quasi-distribution-amplitude (quasi-DA) kernel.  The crossing is implemented by
\begin{equation}
x_1=x,\qquad
x_2=-\bar x,\qquad
y_1=y,\qquad
y_2=-\bar y,
\qquad
\bar x=1-x,\qquad
\bar y=1-y ,
\label{eq:da_limit_vars}
\end{equation}
which map the GPD kinematics onto the Efremov--Radyushkin--Brodsky--Lepage
(ERBL)~\cite{Efremov:1979qk,Lepage:1980fj} kinematics appropriate for distribution amplitudes.  Equation~\eqref{eq:cg_lamet_factorization} becomes
\begin{equation}
\widetilde\varphi_\Gamma(y,P_z,\mu)
=
\int_0^1 dx\,
\mathbb V_\Gamma\!\left(x,y;\frac{P_z}{\mu}\right)
\varphi_\Gamma(x,\mu)
+\mathrm{p.c.},
\label{eq:da_factorization}
\end{equation}
where $\widetilde\varphi_\Gamma$ is the Coulomb-gauge quasi-DA, $\varphi_\Gamma$ the light-cone DA, and $\mathbb V_\Gamma^{(0)}(x,y)=\delta(x-y)$.  The light-cone variable $x$ is restricted to $[0,1]$, while $y$ runs over the real line.

The difference between the ratio and hybrid schemes is contained entirely in the local contribution of Sec.~\ref{mtch_cffs_mm}, so it is enough to cross the ratio kernel and add the same local term as in Eq.~\eqref{eq:zero_momentum_contribution}.  Applying Eq.~\eqref{eq:da_limit_vars} to Eq.~\eqref{eq:mom_gpd_ratio}, and using $x_1x_2=-x\bar x$ and $x_1-x_2=y_1-y_2=1$, gives
\begin{align}
&\mathbb V_{{\rm ratio},\Gamma}^{(1)}
\left(x,y;\frac{P_z}{\mu}\right)
\nonumber\\
&=
2a_s C_F
\bigg\{
\left[
-A_{2,\Gamma}
\frac{|x-y|}{4x\bar x}
+
\frac{1}{2|x-y|}\frac{y}{x}
\right]
\ln\frac{4P_z^2(x-y)^2}{\mu^2}
+
\left[
A_{2,\Gamma}\frac{|y|}{2x}
+
\frac{|y|}{2(x-y)x}
\right]
\ln\frac{4P_z^2y^2}{\mu^2}
-
\frac{3}{4|x-y|}
\nonumber\\
&\quad
-
A_{3,\Gamma}
\left[
-\frac{|x-y|}{4x\bar x}
+
\frac{|y|}{2x}
\right]
+
\frac{x-3y}{2(x-y)}
\frac{\tan^{-1}\!\bigl(\sqrt{x(x-2y)/y^2}\bigr)}
{\sqrt{x(x-2y)}}
+
(x\to\bar x,\ y\to\bar y)
\bigg\}_{+(y)}^{(-\infty,\infty)}.
\label{eq:da_ratio_limit}
\end{align}
Under the crossing limit, the interchange $x_1\leftrightarrow x_2$, $y_1\leftrightarrow y_2$ of Eq.~\eqref{eq:mom_gpd_ratio} becomes $x\to\bar x$, $y\to\bar y$, the exchange of the quark and the antiquark in the meson.  The swapped pair is $(x_2,x_1)=-(\bar x,-x)$, and Eq.~\eqref{eq:mom_gpd_ratio} is even under a simultaneous sign change of all four momentum fractions, which removes the overall minus sign.  In the second attachment $|x-y|$, $x\bar x$ and the first logarithm are unchanged, $\ln(4P_z^2y^2/\mu^2)$ becomes $\ln(4P_z^2\bar y^2/\mu^2)$, and $x-y$ flips sign in the denominators because $\bar x-\bar y=-(x-y)$.   

The logarithms provide a check on the crossing. They all carry the same $\mu$ dependence, and for $0<x,y<1$ their coefficients combine into
\begin{equation}
\mu^2\frac{d}{d\mu^2}
\mathbb V_{{\rm ratio},\Gamma_t}^{(1)}
=
-2a_sC_F
\left[
\frac{y}{x}\left(1+\frac{1}{x-y}\right)\theta(x-y)
+
\frac{\bar y}{\bar x}\left(1+\frac{1}{y-x}\right)\theta(y-x)
\right]_{+(y)}^{[0,1]} ,
\label{eq:erbl_check}
\end{equation}
which reproduces the one-loop ERBL evolution kernel~\cite{Lepage:1980fj}, with the roles of the light-cone and quasi variables as in Eq.~\eqref{eq:da_factorization}. The $1/(x-y)$ poles of the logarithmic coefficients cancel in one region and add in the other, which is what produces the two branches. The remaining finite terms constitute the one-loop quasi-DA matching coefficient.

\section{Coordinate-space representation}
\label{sec:coordinate}

We now carry out the same one-loop matching directly in coordinate space, starting from the SDF formula of Eq.~\eqref{eq:coord_gpd_matching} introduced in Sec.~\ref{sec:factorization}.   
The calculation follows the same organization as in Sec.~\ref{sec:oneloop_mom} but is carried out independently with results in complete agreement. Moreover, this calculation reveals a structural feature that is not transparent in momentum space. 
The Coulomb-gauge coefficient function retains an additional
dependence on the partonic spatial momentum through
$\rho_i =\sqrt{ z_{12}^{\,2}p_{iz}^{\,2}}$. 

At tree level,
\begin{equation}
\mathbf C_\Gamma^{(0)}(\alpha,\beta)
=
\delta(\alpha)\delta(\beta),
\label{eq:coord_tree_kernel}
\end{equation}
so that only $\alpha=\beta=0$ contributes. In this case,
\begin{equation}
z_{12}\big{|}_{\alpha=0}=z_1,
\qquad
z_{21}\big{|}_{\beta=0}=z_2,
\end{equation}
and the equal-time matrix element in Eq.~\eqref{eq:coord_gpd_matching} reduces to the original
light-cone bilocal matrix element evaluated at the corresponding
endpoints.

\subsection{Coordinate-space quasi matrix element at one loop}
\label{sec:coord_one_loop}

The coordinate-space calculation can be organized directly in parallel with the momentum-space calculation in Sec.~\ref{sec:oneloop_mom}. 
We write the one-loop matrix element as
\begin{align}
\widetilde h_\Gamma^{(1)}
&=
ig^2C_F\,\frac12
\int\frac{d^dk}{(2\pi)^d}
\frac{
\bar u(p_2)\gamma^\mu(\slashed p_2-\slashed k)
\Gamma(\slashed p_1-\slashed k)\gamma^\nu u(p_1)
}{
(p_2-k)^2\,k^2\,(p_1-k)^2
}
\mathcal G_{\mu\nu}(k)
e^{-i(p_1\cdot z_1-p_2\cdot z_2-z_{12}\cdot k)}
+\left.\widetilde h_\Gamma^{(1)}\right|_{\rm self}
\notag\\
&=
\mathcal I_{1,\Gamma}+\mathcal I_2+\mathcal I_3.
\label{eq:coord_I123_decomp}
\end{align}
where $\mathcal{I}_{1,\Gamma}$ denotes the contribution from the
$-g_{\mu\nu}$ term, while $\mathcal{I}_2$ and $\mathcal{I}_3$ arise from the remaining two tensor structures of the Coulomb-gauge propagator.  Each $\mathcal I_i$ includes the ladder and external-leg self-energy contributions associated with the corresponding tensor structure of the Coulomb-gauge propagator. As in the momentum-space calculation, the dependence on the Dirac projection
enters only through $\mathcal{I}_{1,\Gamma}$ at leading power.  We use the
shorthand  
\begin{equation}
L_z
=
\ln\left(-\frac{\mu^2 z_{12}^2}{4\, e^{-2\gamma_E}}\right).
\label{eq:Lz_def}
\end{equation}
The contribution from the $-g_{\mu\nu}$ term was obtained in
Ref.~\cite{Yao:2022vtp}.  Expanding the $d$-dimensional result around $d=4-2\epsilon$ and performing the $\overline{\rm MS}$ subtraction,
we obtain
\begin{align}
\mathcal{I}_{1,\Gamma}
=
\frac{\alpha_s C_F}{\pi}
\int_0^1 d\alpha
\int_0^{\bar\alpha} d\beta\,
\left[
-B_{1,\Gamma}\, L_z+B_{2,\Gamma}
\right]
e^{-i(p_1\cdot z_{12}^{\alpha}
      -p_2\cdot z_{21}^{\beta})},
\label{eq:coord_I1_result}
\end{align}
where
\begin{align}
B_{1,\Gamma_t}&=1/2,
\qquad
B_{1,\Gamma_z}=1/2,
\qquad
B_{1,\Gamma_\perp}=0,
\na
B_{2,\Gamma_t}&=1/2,\qquad
B_{2,\Gamma_z}=3/2,\qquad
B_{2,\Gamma_\perp}=0 .
\label{eq:B_coord_values}
\end{align}

The second contribution, $\mathcal{I}_2$, generates the nontrivial coordinate-space structure specific to the Coulomb-gauge propagator. In particular, the additional denominator introduces an explicit dependence on the longitudinal partonic momentum $p_z$ and leads to nontrivial parameter integrals involving modified Bessel functions. The endpoint-singular part of these integrals can be isolated using the small-argument behavior of the Bessel functions and integrated analytically.  The remaining finite part is reduced, using relations between {Bessel functions} $K_1$ and $K_0$ together with an integration by parts, to a boundary contribution and a finite one-dimensional integral. The result can then be written as  
\begin{align}
\mathcal I_2
&=
2a_s C_F
\int_0^1 d\alpha
\int_0^{\bar\alpha} d\beta\,
e^{-i(p_1\cdot z_{12}^{\alpha}
      -p_2\cdot z_{21}^{\beta})}
\Bigg\{
\Bigg[
\left[
-\frac{\bar\alpha}{\alpha}L_z
+\frac{\lambda(\alpha,\rho_1)}{\alpha}
-\frac{3\,\mathcal L(\alpha,\rho_1)}{2\sqrt{\alpha}}
\right]_{+(0)}^{[0,1]}
+\frac{3}{2\sqrt{\alpha}}
\left[
K_0\!\left( \rho_1 \sqrt{\alpha\bar\alpha}\right)
+\mathcal L(\alpha,\rho_1)
\right]
\notag\\
&\qquad
-  \frac{2}{\alpha} 
\left[
K_0\!\left(\rho_1\sqrt{\alpha\bar\alpha}\right)
+\mathcal K_{\rm rem}(\alpha,\rho_1)
+\frac12\lambda(\alpha,\rho_1)
\right]
\Bigg]\delta(\beta)
-\frac{L_z}{2}\delta(\alpha)\delta(\beta)
+\left(
\alpha\leftrightarrow\beta,\,
p_{1}\leftrightarrow p_{2}
\right)
\Bigg\},
\label{eq:coord_I2_result}
\end{align}
where 
\begin{equation}
\mathcal L(\alpha, \rho_i)
\equiv
\ln\left(
\frac{\rho_i \sqrt{ \alpha\bar\alpha}}{2e^{-\gamma_E}}
\right),
\qquad
\lambda(\alpha,\rho_i)
\equiv
\ln\frac{\rho_i^2\alpha^2(1-\sqrt{\alpha})}{(1+\sqrt{\alpha})e^{-2\gamma_E}}.
\label{eq:coord_log_defs}
\end{equation}
The finite remainder is defined by
\begin{align}
\mathcal K_{\rm rem}(\alpha,\rho_i)
&=
\int_0^\infty d\kappa \,\cos(\rho_i \kappa)
\left[
\frac{\bar\alpha}
{\kappa+\sqrt{\alpha\kappa^2+\alpha^2\bar\alpha}}
-\frac{1-\sqrt{\alpha}}
{\sqrt{\kappa^2+\alpha\bar\alpha}}
\right].
\label{eq:Krem_coord_def}
\end{align}

The three terms in Eq.~\eqref{eq:coord_I2_result} have different origins in this reduction.  The term proportional to $L_z$ results from the endpoint-singular part of the parameter integral, whereas the $K_0$ term contains the boundary contribution generated by the integration by parts.  The remaining finite dependence is encoded in ${\cal K}_{\rm rem}$.  A detailed derivation, including the isolation of the Bessel-function singularity and the reduction of the finite remainder, is presented in Appendix~\ref{app:coord_integrals}.

The last contribution, $\mathcal{I}_3$, originates from the $k_\mu k_\nu$ term of the Coulomb-gauge propagator.   After Feynman parametrization and the loop-momentum integration, it can be written as 
\begin{align}
\mathcal{I}_3
=
2a_s C_F
L_z\,
e^{-i(p_1\cdot z_1-p_2\cdot z_2)} .
\label{eq:coord_I3_result}
\end{align}

Equations~\eqref{eq:coord_I1_result},
\eqref{eq:coord_I2_result}, and
\eqref{eq:coord_I3_result} give the complete one-loop matrix
element, including the external-leg self-energy contributions.
The remaining step is the subtraction defining the
renormalization prescription used for matching; no additional
self-energy contribution is to be added.

\subsection{Coordinate-space matching coefficient}

Combining the vertex and self-energy contributions and subtracting the zero-momentum matrix element gives the one-loop coordinate-space matching coefficient in the $\overline{\rm MS}$ scheme.  It splits into a nonlocal ratio contribution and a local term,
\begin{align}
\mathbf C_\Gamma^{(1)}(\alpha,\beta,z_{12}^2\mu^2;\rho_1,\rho_2)
=
\mathbf C_{{\rm ratio},\Gamma}^{(1)}(\alpha,\beta,z_{12}^2\mu^2;\rho_1,\rho_2)
+\delta(\alpha)\delta(\beta)\,c_\Gamma^{(z)} .
\label{eq:coord_kernel_decomp}
\end{align}
The local term is
\begin{align}
c_{\Gamma_t}^{(z)}
=
2a_s C_F\left(-\frac12 L_z+\frac12
\right),
\qquad
c_{\Gamma_z}^{(z)}
=
c_{\Gamma_t}^{(z)} + 2a_s C_F,
\qquad
c_{\Gamma_\perp}^{(z)}
=0.
\label{eq:coord_cGamma}
\end{align}
and the ratio contribution reads
\begin{align}
&\mathbf C_{{\rm ratio},\Gamma}^{(1)}
(\alpha,\beta,z_{12}^2\mu^2;\rho_1,\rho_2)
\notag\\
&=
2a_s C_F
\Bigg\{
\Bigg[
-B_{1,\Gamma}L_z+B_{2,\Gamma}
+\left(
-\frac{\bar\alpha}{\alpha}L_z
+\frac{\lambda(\alpha,\rho_1)}{\alpha}
-\frac{3\,\mathcal L(\alpha,\rho_1)}{2\sqrt{\alpha}}
\right)\delta(\beta)
\Bigg]_{+(0)} +\frac{3}{2\sqrt{\alpha}}
\left[
K_0\!\left(\rho_1\sqrt{\alpha\bar\alpha}\right)
+\mathcal L(\alpha,\rho_1)
\right]\delta(\beta)
\notag\\
&
- \frac{2}{\alpha} 
\left[
K_0\!\left(\rho_1\sqrt{\alpha\bar\alpha}\right)
+\mathcal K_{\rm rem}(\alpha,\rho_1)
+\frac12\lambda(\alpha,\rho_1)
\right]\delta(\beta)
+\left(
\alpha\leftrightarrow\beta,\,
\rho_1\leftrightarrow\rho_2
\right)
\Bigg\}.
\label{eq:coord_ratio_kernel}
\end{align}
In Eq.~\eqref{eq:coord_ratio_kernel},  
the first term forms a pure plus function over the interval $[0,1]$, while the remaining terms
depend explicitly on the external momenta through $\rho_1$ and $\rho_2$. Although the coefficient has this additional momentum dependence, in the short-distance region
$|z_{12}p_{iz}|\ll 1$, the leading short-distance coefficient is expected to be independent of the external momenta and to
agree with the zero-momentum forward result $C_0$.

To illustrate this, we consider the forward
matrix element and compare its short-distance limit at fixed $p_z$ with its zero-momentum limit at fixed $z$. At one loop, both are determined by the zero-momentum coefficient
$C_{0,\Gamma}^{(1)}(z^2\mu^2)$:
\begin{align}
\lim_{p_z\to 0}
\widetilde h_{\Gamma}^{(1)}(zp_z,z^2\mu^2)
&= C_{0,\Gamma}^{(1)}(z^2\mu^2),
\qquad \text{at fixed } z, \label{eq:zero_momentum_limit}
\\
\widetilde h_{\Gamma}^{(1)}(zp_z,z^2\mu^2)\Big|_{z\to 0}
&= C_{0,\Gamma}^{(1)}(z^2\mu^2),
\qquad 
\text{at fixed } p_z.
\label{eq:short_distance_limit}
\end{align}
The leading short-distance coefficient is therefore independent of the external momentum at one loop. Moreover, the $p_z\to0$ limit commutes with the $\epsilon$ expansion, consistent with a smooth zero-momentum limit. The details of these two limits are discussed in Appendix~\ref{app:limits}. 

With the complete coordinate-space kernel at hand, we now verify that its Fourier transform reproduces the one-loop matching coefficient derived independently in momentum space. 
Upon Fourier transformation, the explicit logarithmic terms in Eq.~\eqref{eq:coord_ratio_kernel} reproduce the physical-region logarithms in Eq.~\eqref{eq:mom_gpd_ratio}. The $K_0$ contribution and the finite remainder ${\cal K}_{\rm rem}$ must be combined before the final parameter integration; together they reproduce the full-real-axis arctangent term in Eq.~\eqref{eq:mom_gpd_ratio}. This agreement provides a nontrivial consistency check between the two representations. 

The coordinate-space representation makes an additional feature of the matching coefficient manifest.  The kernel depends on the partonic longitudinal momenta through $\rho_1$ and $\rho_2$, and not only on $z_{12}^2\mu^2$.  In a hadronic matrix element these momenta are fixed by the momentum fractions of the convolution, so the $\rho_i$ have to be kept inside the integral.

\subsection{PDF and DA limits}
\label{sec:coord_pdf_da_limits} 

We now consider the forward and crossed limits of the coordinate-space matching kernel, which provide complementary consistency checks for different kinematics of the general quasi-GPD result. The resulting kernels are useful for various purposes in practice.

\subsubsection{Forward limit}

In the forward limit $p_1=p_2=p$ and $\Delta=0$, so that the combinations of Eq.~\eqref{eq:rho_def} collapse to one,
\begin{equation}
\rho\equiv \sqrt{z_{12}^2p_z^2} =|\nu|.
\label{eq:coord_nu_forward}
\end{equation}
Here $\nu=z_{12}p_z$ is the dimensionless longitudinal separation. The two shift parameters then enter only through their sum.  Indeed, the separation carried by the light-cone matrix element in Eq.~\eqref{eq:coord_gpd_matching} is
\begin{equation}
z_{12}^{\alpha}-z_{21}^{\beta}
=
(1-\alpha-\beta)\,z_{12}
\equiv
\bar u\,z_{12},
\qquad
u=\alpha+\beta,
\qquad
\bar u=1-u .
\label{eq:coord_u_def}
\end{equation}
Inserting $1=\int_0^1du\,\delta(u-\alpha-\beta)$ in Eq.~\eqref{eq:coord_gpd_matching} therefore carries out one of the two parameter integrations, and the factorization formula becomes a single convolution with the light-cone PDF, 
\begin{equation}
\widetilde{\mathcal  M}_\Gamma\!\left(\nu_H,z_{12}^2\mu^2\right)
=
\int_{-1}^1 dx\,
f_\Gamma(x,\mu)\,
{\cal C}_\Gamma\!\left(x\,\nu_H,\,z_{12}^2\mu^2\right)
+\mathrm{p.c.},
\qquad
\nu_H=z_{12}P_z ,
\label{eq:hadronic_coord_fact}
\end{equation}
where $\mathrm{p.c.}$ denotes power-suppressed corrections, $\widetilde{\mathcal  M}_\Gamma$ is the quasi matrix element of  {PDF}%
, and the coefficient function is
\begin{equation}
{\cal C}_\Gamma\!\left(\nu ,z_{12}^2\mu^2\right)
=
\int_0^1 du\,
 \mathrm{C}_{\Gamma }\!\left(u,z_{12}^2\mu^2;|\nu|\right)
e^{i\bar{u}\,\nu} .
\label{eq:calC_def}
\end{equation}
The struck parton carries a fraction $x$ of the hadron momentum, so its variable is $\nu=x\nu_H$, and this is what appears in ${\cal C}_\Gamma$.  

At tree level $\mathrm{C}_{\Gamma}^{(0)}=\delta(u)$ and ${\cal C}_\Gamma^{(0)}=e^{i\nu}$, so that Eq.~\eqref{eq:hadronic_coord_fact} returns the light-cone matrix element at separation $z_{12}$.  The local term therefore sits at $u=0$, which is also where the plus prescription below is defined.

At one loop the single-variable kernel splits, as in Eq.~\eqref{eq:coord_kernel_decomp}, into a ratio contribution and a local term,
\begin{equation}
\mathrm{C}_{\Gamma }^{(1)}\!\left(u,z_{12}^2\mu^2;|\nu|\right)
=
\mathrm{C}_{{\rm ratio},\Gamma}^{(1)}\!\left(u,z_{12}^2\mu^2;|\nu|\right)
+\delta(u)\,c_\Gamma^{(z)} ,
\label{eq:coord_pdf_general}
\end{equation}
with $c_\Gamma^{(z)}$ unchanged from Eq.~\eqref{eq:coord_cGamma}, since it does not depend on the external kinematics.  Reducing Eq.~\eqref{eq:coord_ratio_kernel} gives
\begin{align}
\mathrm{C}_{{\rm ratio},\Gamma}^{(1)}\!\left(u,z_{12}^2\mu^2;|\nu|\right)
&=
2a_s C_F \bigg\{ \bigg[
\!-\!\left(
2B_{1,\Gamma}\, u
+\frac{2\bar u}{u}
\right)L_z
+2B_{2,\Gamma}\,u
+\frac{2\lambda(u,|\nu|)}{ u}
\!-\!\frac{3\,\mathcal L(u,|\nu|)}{\sqrt{ u}}
\bigg]_{+(0)}
\notag\\
&
\!+\!\frac{3}{\sqrt{u}}
\left[
K_0\!\left(|\nu|\sqrt{u\bar u }\right)
\!+\!\mathcal L( u,|\nu|)
\right] - \frac{4}{ u }\left[
K_0\!\left(|\nu|\sqrt{u\bar u }\right)
+\mathcal K_{\rm rem}(  u ,|\nu|)
+\frac12\lambda(  u,|\nu| )
\right]\bigg\} .
\label{eq:coord_pdf_gamma0_ratio}
\end{align}
The factors of two relative to Eq.~\eqref{eq:coord_ratio_kernel} come from the two endpoint attachments, which the $\alpha\leftrightarrow\beta$ interchange maps onto the same value of $u$.  
We have verified at the hadron level that the Fourier transform of Eq.~\eqref{eq:coord_pdf_gamma0_ratio} reproduces the momentum-space kernel in Eq.~\eqref{eq:pdf_ratio_limit}, with $p_z=xP_z$ and Fourier momentum $yP_z$. For the unpolarized channel, integrating our kernel with the Fourier phase as in Eq.~\eqref{eq:calC_def} gives a coordinate-space
coefficient $\mathcal C_{\Gamma_t}(\nu,z_{12}^2\mu^2)$ that agrees with the one-loop result of Ref.~\cite{Gao:2023lny}.
Although the two kernels have different integration domains, they provide equivalent representations of the same coefficient.

As discussed in Eqs.~\eqref{eq:zero_momentum_limit} and
\eqref{eq:short_distance_limit} the leading short-distance behavior at fixed $p_z$ {($|z_{12}p_z|\ll 1$) is independent of the external parton momentum  and agrees with the zero-momentum result at fixed $z_{12}$. The momentum-dependent terms are suppressed as $z_{12}\to 0$.} 

For completeness, we also consider the $p_z\to\infty$ limit at fixed $z_{12}$ with $0<z_{12}\ll\Lambda_{\rm QCD}^{-1}$. For $\nu=z_{12}p_z>0$, the unpolarized coordinate-space coefficient behaves as
\begin{align}
\lim_{\nu\to\infty}
\mathcal C_{\Gamma_t}(\nu,z_{12}^2\mu^2)
\simeq {}&e^{i\nu}\bigg\{1+2a_sC_F\bigg[
-2L_\nu^2+(2L_z+6)L_\nu
-12+\frac{2\pi^2}{3}-2L_z
+i\pi(L_z+2\ln2) 
\bigg]\bigg\}
+O(\alpha_s^2),
\label{eq:coord_pdf_large_pz}
\end{align}
where $L_\nu=\ln|\nu|+\gamma_E$. For comparison, the matching coefficient for the gauge-invariant quasi-GPD in the same limit is
\begin{align}
\lim_{\nu\to\infty}
\mathcal C_{\Gamma_t}^{\rm GI}
(\nu,z_{12}^2\mu^2)
\simeq{}&e^{i\nu}\bigg\{1+2a_sC_F\bigg[
-2L_\nu^2+2(L_z+1)L_\nu
+\frac{\pi^2}{6}
+i\pi(L_z+1-2L_\nu) 
\bigg]\bigg\}
+O(\alpha_s^2).
\label{eq:coord_pdf_large_pz_GI}
\end{align} 
Both coefficients have the same
$-2L_\nu^2+2L_zL_\nu$ structure, while their single logarithms and finite terms differ. This similarity suggests that methods developed for threshold resummation in the gauge-invariant
case~\cite{Gao:2021hxl,Ji:2023pba} may provide a starting point for studying the resummation of these logarithms in Coulomb gauge, which will be presented in a future work.

\subsubsection{DA limit}

We now consider the crossed kinematics relevant for meson DA. At the partonic level, the longitudinal momenta are taken as
\begin{equation}
p_{1z}=xP_z,
\qquad
p_{2z}=-\bar{x}P_z,
\label{eq:coord_DA_crossing}
\end{equation}
where $x\in[0,1]$. The corresponding momentum-dependent arguments of the
coordinate-space coefficient are
\begin{equation}
\rho_1=\sqrt{x^2 z_{12}^2P_z^2},
\qquad
\rho_2=\sqrt{\bar{x}^2 z_{12}^2P_z^2}.
\label{eq:coord_DA_rho}
\end{equation}

The coordinate-space quasi-DA matrix element can be matched onto the light-cone DA as
\begin{align}
\widetilde{\mathcal M}_{\Gamma}^{\rm DA}(z_1,z_2;P_z)
={}&
\int_0^1 dx\,\phi_{\Gamma}(x,\mu)
\int_0^1 d\alpha
\int_0^{\bar\alpha}d\beta\,
\mathcal C_{\Gamma}
\left(
\alpha,\beta,z_{12}^{2}\mu^{2};
\rho_1,\rho_2
\right) 
e^{iP_z\left(xz_{12}^{\alpha}
+\bar{x}z_{21}^{\beta}\right)}
+\text{p.c.},
\label{eq:coord_DA_matching}
\end{align}
where $\phi_{\Gamma}(x,\mu)$ is the light-cone DA and the shifted coordinates are the same as in Eq.~\eqref{eq:shift_coordinate}.
The coefficient in Eq.~\eqref{eq:coord_DA_matching} is the same nonforward coefficient given in Eqs.~\eqref{eq:coord_kernel_decomp}--\eqref{eq:coord_ratio_kernel}, evaluated with the crossed kinematics in Eq.~\eqref{eq:coord_DA_crossing}. The momentum dependence through both $\rho_1$ and $\rho_2$ remains inside the convolution with the light-cone DA.

\section{Summary}
\label{sec:summary}

The {Coulomb-gauge-fixed bilocal quark operators without a connecting gauge link} can be consistently extended to quark quasi-GPDs within LaMET. We have calculated the one-loop matching coefficients for the unpolarized, helicity,
and transversity channels. In each case, the infrared structure of the quasi-GPD agrees with that of the corresponding light-cone GPD, yielding an infrared-safe matching coefficient. The same short-distance coefficient applies to all GPDs associated with a given Dirac channel. As checks of the nonforward result, we have considered the forward and crossed limits, which give the corresponding quasi-PDF and quasi-DA matching coefficients.

We have also calculated the matching coefficients independently in coordinate space. Their Fourier transforms reproduce the momentum-space results. The coordinate-space calculation makes
the dependence on the longitudinal partonic momenta explicit: in addition to $z_{12}^{2}\mu^{2}$, the Coulomb-gauge kernel depends on combinations such as $\sqrt{z_{12}^2p_{iz}^2}$. This dependence remains inside the convolution with the light-cone GPD in a hadronic matrix element. In contrast, the conventional Wilson-line short-distance coefficient depends only on
$z_{12}^{2}\mu^{2}$. We have further examined the short-distance limit at fixed partonic momentum and found that its leading contribution agrees with the zero-momentum result
at one loop.

These results provide the one-loop matching coefficients for the Coulomb-gauge quark {quasi- GPDs, PDFs, and DAs, which can be applied to their lattice calculations.}

\section*{ACKNOWLEDGMENTS}

This material is based upon work supported by the U.S.~Department of Energy, Office of Science, Office of Nuclear Physics through Contract No.~DE-SC0012704, Contract No.~DE-AC02-06CH11357, Contract No.\
DE-FG-88ER40388 and within the frameworks of Scientific Discovery through Advanced Computing (SciDAC) award Fundamental Nuclear Physics at the Exascale and Beyond.  
This work is also supported by the Topical Collaboration in Nuclear Theory Quark Gluon Tomography (QGT) under Award DE-SC0023646. 
The work of Wei-Yang Liu is supported by the U.S. Department of Energy, Office of Science, Office of Nuclear Physics under Contract No.~89243126CSC000213. YZ also acknowledges support from the U.S. Department of Energy, Office of Science, Office of Nuclear Physics, through the Early Career Award under Contract No.~DE-SCL0000017.

\appendix 

\section{Simplification of the momentum-space integrals}
\label{app:i2_reduction}

This appendix records the simplification of the two Coulomb-gauge integrals \(I_2\) and \(I_3\) discussed in Sec.~\ref{sec:oneloop_mom}.  Only the steps that affect the final matching coefficient are displayed.  Theses terms are independent of the Dirac projection at leading power, while all Dirac projection dependence of the ladder diagram is contained in \(I_{1,\Gamma}\).

The \(I_2\) contribution comes from the temporal part of the gluon propagator proportional to \((n\cdot k)(k_\mu n_\nu+k_\nu n_\mu)\). Before the large-\(P_z\) projection, this term has the form
\begin{align}
I_2
&=
i g^2 C_F \frac12
\int\frac{d^d k}{(2\pi)^d}
\frac{
\bar u(p_2)
\gamma^\mu(\slashed p_2-\slashed k)\Gamma
(\slashed p_1-\slashed k)\gamma^\nu
u(p_1)
}{
(p_2-k)^2\,k^2\,(p_1-k)^2
}
\frac{(n\cdot k)(k_\mu n_\nu+k_\nu n_\mu)}
{-k^2+n^2(n\cdot k)^2}
\delta\!\left[(x_1-y_1)P_z-k^z\right].
\label{eq:I2_original_app}
\end{align}
Using the on-shell equations of motion and expanding at large \(P_z\), the numerator becomes proportional to the tree-level bilinear \(\bar u(p_2)\Gamma u(p_1)\).  After combining the quark and gluon denominators with one Feynman parameter and suppressing this common bilinear, the contribution from one external leg can be written as
\begin{align}
I_2
&=
-ig^2 C_F \,P_z
\sum_{i=1,2}
\int_0^1 d\alpha
\int\frac{d^d k}{(2\pi)^d}
\frac{
{\cal N}_{2,i}
}{
(k^2)^2
\left[
k_\perp^2+(k^z+\alpha x_i P_z)^2
\right]
}
\,
\delta\!\left[
(x_1-y_1)P_z-k^z-\alpha x_i P_z
\right],
\label{eq:I2_reduced_integral}
\end{align}
where
\begin{equation}
{\cal N}_{2,i}
=
-(k^0)^2
+
2\alpha\bar{\alpha}(x_iP_z)^2
-
\alpha x_iP_z\, k^z .
\label{eq:I2_reduced_numerator}
\end{equation}
Here \(\bar\alpha=1-\alpha\), and \(i=1,2\) labels the two possible attachments to the external quark lines.  The leading-power kinematics \(p_i^0\simeq p_i^z=x_iP_z\) has been used.  The delta function fixes the longitudinal loop momentum,
\begin{equation}
k^z=(x_1-y_1-\alpha x_i)P_z ,
\label{eq:kz_fixed_app}
\end{equation}
so that the denominator of the Coulomb-gauge propagator becomes \(k_\perp^2+(x_1-y_1)^2P_z^2\).  The remaining integrations are standard. The \(k^0\) integral is evaluated by contour integration, followed by the transverse integral using an additional Feynman parametrization. Combining these contributions gives Eq.~\eqref{eq:I2_result}.

The \(I_3\) term is simpler.  It comes from the \(k_\mu k_\nu\) part of the Coulomb-gauge propagator and reduces at leading power to
\begin{align}
I_3
&=
-ig^2 C_F \,P_z
\int\frac{d^d k}{(2\pi)^d}
\frac{1}{k^2\,\vec k^{\,2}}
\delta\!\left[(x_1-y_1)P_z-k^z\right]
\nonumber\\
&=
-g^2 C_F
\int\frac{d^{d-2}k_\perp}{(2\pi)^{d-2}}
\frac{P_z}{4\pi\left[k_\perp^2+(x_1-y_1)^2P_z^2\right]^{3/2}}
\nonumber\\
&=
-2a_s C_F\,
\frac{1}{|x_1-y_1|},
\label{eq:I3_app}
\end{align}
where \(x_1-y_1=x-y\).  Like \(I_2\), this contribution does not depend on the Dirac projection.

\section{Coordinate-space calculation of \texorpdfstring{$\mathcal{I}_2$}{I2}}
\label{app:coord_integrals}

This appendix derives the coordinate-space expression for the Coulomb-gauge contribution \(\mathcal I_2\) defined in Eq.~\eqref{eq:coord_I2_result}.  Compared to the Feynman-gauge-like term, \(\mathcal I_2\) exhibits the instantaneous denominator \(\vec k^{\,2}\), which produces modified Bessel functions and an endpoint singularity.  The strategy is to isolate this singular part analytically and leave the remaining finite dependence in a one-dimensional integral.

We work in the forward kinematics with momentum $p$ and write $z$ for $z_{12}$ and $\nu=zp_z$.   
The {off-forward} result can be obtained straightforwardly by generalizing the same procedure to the two endpoints of the bilocal operator separately.
We keep the coupling as $g^2$ in the $d$-dimensional expressions and use $g^2=16\pi^2a_s$ in the final result.
\subsection{Integral decomposition}
\label{app:coord_decomposition}
The contribution from the second tensor structure of the Coulomb-gauge propagator is
\begin{align}
\mathcal I_2
={}&
ig^2 C_F
\left(
\frac{\mu^2e^{\gamma_E}}{4\pi}
\right)^\epsilon
\frac{1}{2p_0}
\int\frac{d^dk}{(2\pi)^d}
\frac{
\bar u(p)\gamma^\mu(\slashed p-\slashed k)
\Gamma(\slashed p-\slashed k)\gamma^\sigma u(p)
}{
k^2(p-k)^4
}
\nonumber\\
&\times
\frac{
(n\cdot k)(k_\mu n_\sigma+k_\sigma n_\mu)
}{
-k^2+n^2(n\cdot k)^2
}
(e^{i(p_z-k_z)z}-e^{ip_z z}).
\label{eq:app_I2_start}
\end{align}
At leading power, the numerator algebra reduces this expression to
\begin{align}
\mathcal I_2
={}&
-ig^2 C_F
\left(
\frac{\mu^2e^{\gamma_E}}{4\pi}
\right)^\epsilon
\frac{1}{2p_0}
\int\frac{d^dk}{(2\pi)^d}
\frac{
2k_0\left[4(p_0-k_0)p_0+2k\cdot p\right]
}{
k^2(p-k)^2\vec{k}^{\,2}
}
e^{ip_zz}
\left(e^{-ik_zz}-1\right).
\label{eq:app_I2_reduced}
\end{align}
The term that carries the phase factor $e^{-ik_z z}$ is the real contribution, generating the nontrivial part of coordinate-space matching kernel. 

The term proportional to $e^{ip_zz}$ is the quark
self-energy contribution associated with the same tensor
structure, which we denote by $\mathcal I_2^{\rm vir}$.
The ladder (real) contribution%
is separated into three terms,
\begin{equation}
\mathcal I_2
=
a_1+a_2+a_3+\mathcal I_2^{\rm vir}.
\label{eq:app_I2_decomposition}
\end{equation}
The virtual contribution will be evaluated in
Appendix~\ref{app:coord_combined}. We first consider the
three terms in the ladder diagram. 

For \(a_1\), the identity \(k_0^2=k^2+\vec k^{\,2}\) separates the covariant two-point denominator from the spatial Coulomb denominator.  After Feynman parametrization and the transverse integrations,
\begin{align}
a_1
={}&
\frac{g^2C_F}{2\pi^2}
\int_0^1d\alpha\,
\left\{
\frac{1}{\sqrt{\alpha}}\,
K_0\!\left(
|\nu|\sqrt{\alpha\bar\alpha}
\right)
+
\frac{1}{2}
\left[
\frac{1}{\epsilon}
+L_z
\right]
\right\}
e^{i\bar\alpha\nu},
\label{eq:app_a1}
\end{align}
where \(L_z\) is defined in Eq.~\eqref{eq:Lz_def}.  The first term comes from the Coulomb denominator, while the second is the ordinary massless two-point integral.

For \(a_2\), the on-shell identity
\begin{equation}
2k\cdot p=k^2-(p-k)^2
\label{eq:app_onshell_identity}
\end{equation}
removes one of the propagators.  The scaleless term vanishes, and the remaining term is again the Coulomb Fourier integral:
\begin{align}
a_2
={}&
-\frac{g^2C_F}{8\pi^2}
\int_0^1d\alpha\,
\frac{1}{\sqrt{\alpha}}\,
K_0\!\left(
|\nu|\sqrt{\alpha\bar\alpha}
\right)
e^{i\bar\alpha\nu}.
\label{eq:app_a2}
\end{align}

For \(a_3\), it contains the endpoint singularity.  After combining the all denominators through Feynman parametrization and integrating over the transverse momenta, the remaining longitudinal Fourier integral gives 
\begin{align}
a_3
={}&
g^2C_F
\left(
\frac{\mu^2e^{\gamma_E}}{4\pi}
\right)^\epsilon
\int_0^1d\alpha
\int_\alpha^1d\beta\,
(2\pi)^{-2+\epsilon}
z^{1+\epsilon}
(p_z^2)^{\frac{1-\epsilon}{2}}
(\alpha^2)^{-\frac{\epsilon}{2}}
\nonumber\\
&\times
\beta^{-1+\frac{\epsilon}{2}}
(1-\beta)^{-\frac{1+\epsilon}{2}}
K_{1+\epsilon}\!\left(
|\nu|\,\alpha
\sqrt{\frac{1-\beta}{\beta}}
\right)
e^{i\bar\alpha\nu}.
\label{eq:app_a3_bessel}
\end{align}
The upper endpoint \(\beta=1\) is the small-argument region of \(K_{1+\epsilon}\) and contains the infrared singularity.  We therefore separate the endpoint term before setting \(\epsilon\to0\).

\subsection{Endpoint subtraction and finite remainder}
\label{app:coord_endpoint}
Let $F(\alpha,\beta,\epsilon)$ denote the integrand of
Eq.~\eqref{eq:app_a3_bessel}, excluding the overall factor
$g^2C_F(\mu^2e^{\gamma_E}/4\pi)^\epsilon$ and the phase
$e^{i\bar\alpha\nu}$. Using
\[
K_{1+\epsilon}(w)
=
2^\epsilon\Gamma(1+\epsilon)w^{-1-\epsilon}
+\cdots ,
\qquad w\to0,
\]
we obtain the subtraction term
\begin{equation}
F_{\rm sub}(\alpha,\beta,\epsilon)
=
\frac{2^\epsilon\Gamma(1+\epsilon)}
     {(2\pi)^{2-\epsilon}}
(p_z^2)^{-\epsilon}
\alpha^{-1-2\epsilon}
\beta^{-1/2+\epsilon}
(1-\beta)^{-1-\epsilon}.
\label{eq:app_F_sub}
\end{equation}
We then separate the parameter integral as
\begin{equation}
\int_\alpha^1 d\beta\,F
=
\int_\alpha^1 d\beta\,F_{\rm sub}
+
\int_\alpha^1 d\beta\,(F-F_{\rm sub}).
\label{eq:app_endpoint_split}
\end{equation}
The first term contains the endpoint divergence and must be
evaluated before expanding in $\epsilon$. The second term is
integrable at $\beta=1$, so its limit $\epsilon\to0$ can be taken directly.  

The singular part can be integrated in terms of the incomplete
beta function:
\begin{equation}
\int_\alpha^1 d\beta\,F_{\rm sub}
=
\frac{2^\epsilon\Gamma(1+\epsilon)}
     {(2\pi)^{2-\epsilon}}
(p_z^2)^{-\epsilon}
\alpha^{-1-2\epsilon}
B_{1-\alpha}\!\left(-\epsilon,\frac12+\epsilon\right).
\label{eq:app_Fsub_integrated}
\end{equation}
For fixed $0<\alpha<1$, its beta-function factor has the expansion
\begin{equation}
B_{1-\alpha}\!\left(-\epsilon,\frac12+\epsilon\right)
=
-\frac{1}{\epsilon}
+
\ln\frac{4(1-\sqrt\alpha)}{1+\sqrt\alpha}
+O(\epsilon).
\label{eq:app_beta_expansion}
\end{equation}
The remaining factor $\alpha^{-1-2\epsilon}$ is singular at
$\alpha=0$ and must be expanded using plus distribution. We define the
plus function on $[0,1]$ by
\begin{equation}
\int_0^1 d\alpha\,[h(\alpha)]_{+(0)}\varphi(\alpha)
=
\int_0^1 d\alpha\,h(\alpha)
\bigl[\varphi(\alpha)-\varphi(0)\bigr],
\label{eq:app_plus_def}
\end{equation}
where $\varphi$ is a smooth test function. Thus,
\begin{equation}
\alpha^{-1-2\epsilon}
=
-\frac{\delta(\alpha)}{2\epsilon}
+
\left[\frac1\alpha\right]_{+(0)}
-
2\epsilon
\left[\frac{\ln\alpha}{\alpha}\right]_{+(0)}
+O(\epsilon^2).
\label{eq:app_power_distribution}
\end{equation}

Restoring the dimensional-regularization prefactor and expanding
the full expression in Eq.~\eqref{eq:app_a3_bessel} gives
\begin{align}
&g^2C_F
\left(\frac{\mu^2e^{\gamma_E}}{4\pi}\right)^\epsilon
\int_\alpha^1 d\beta\,F_{\rm sub}
=
\frac{g^2C_F}{8\pi^2}
\Bigg\{
2\left[\frac1\alpha\right]_{+(0)}
\left[
-\frac1{\epsilon_{\rm IR}}
-\ell_p
+\ln\frac{1-\sqrt\alpha}{1+\sqrt\alpha}
\right]
+
4\left[\frac{\ln\alpha}{\alpha}\right]_{+(0)}
\nonumber\\
&\hspace{4.5cm}
+\delta(\alpha)
\left[
\frac1{\epsilon_{\rm IR}^2}
+\frac{\ell_p}{\epsilon_{\rm IR}}
+\frac12\ell_p^2
+\frac{5\pi^2}{12}
\right]
\Bigg\}
+O(\epsilon),
\label{eq:app_endpoint_expanded}
\end{align}
where $\ell_p=\ln[\mu^2/(4p_z^2)]$.
The finite delta coefficient requires the $O(\epsilon)$ terms
in the beta function and the dimensional prefactors, which
must be retained before multiplying the endpoint poles.
In Eq.~\eqref{eq:app_endpoint_expanded}, the plus function is only defined on $1/\alpha$ in the first term.

We next evaluate the finite difference in
Eq.~\eqref{eq:app_endpoint_split}. At $\epsilon=0$, define
\[
w(\beta)=|\nu|\alpha\sqrt{\frac{1-\beta}{\beta}}.
\]
The difference of the two integrands becomes
\begin{equation}
F(\alpha,\beta,0)-F_{\rm sub}(\alpha,\beta,0)
=
\frac{1-w(\beta)K_1(w(\beta))}
     {4\pi^2\alpha(\beta-1)\sqrt\beta}.
\label{eq:app_finite_integrand}
\end{equation}
Since $1-wK_1(w)=O(w^2\ln w)$, the remaining singularity
at $\beta=1$ is logarithmic and integrable.

Using the identity
\[
\frac{d}{dw}\bigl[K_0(w)+\ln w\bigr]
=
\frac{1-wK_1(w)}{w},
\]
we obtain the following through integration by parts
\begin{align}
&\int_\alpha^1 d\beta\,
\bigl[F(\alpha,\beta,0)-F_{\rm sub}(\alpha,\beta,0)\bigr]
=
\left.
\frac{\sqrt\beta}{2\pi^2\alpha}
\bigl[K_0(w(\beta))+\ln w(\beta)\bigr]
\right|_{\beta=\alpha}^{\beta=1}
-\frac{1}{4\pi^2\alpha}
\int_\alpha^1\frac{d\beta}{\sqrt\beta}\,
\bigl[K_0(w(\beta))+\ln w(\beta)\bigr].
\label{eq:app_finite_IBP}
\end{align}
The upper boundary is finite because
$K_0(w)+\ln w\to\ln2-\gamma_E$ as $w\to0$.
At the lower boundary,
$w(\alpha)=|\nu|\sqrt{\alpha\bar\alpha}$.

The logarithmic integral can be evaluated analytically.
For the Bessel contribution, we use
\begin{equation}
\frac12\int_\alpha^1\frac{d\beta}{\sqrt\beta}\,
K_0\!\left(
|\nu|\alpha\sqrt{\frac{1-\beta}{\beta}}
\right)
=
(1-\sqrt\alpha)
K_0\!\left(|\nu|\sqrt{\alpha\bar\alpha}\right)
+\mathcal K_{\rm rem}(\alpha,\nu),
\label{eq:app_K_decomposition}
\end{equation}
where
\begin{equation}
\mathcal K_{\rm rem}(\alpha,|\nu|)
=
\int_0^\infty d\kappa \,\cos(|\nu| \kappa)
\left[
\frac{\bar\alpha}
{\kappa+\sqrt{\alpha\kappa^2+\alpha^2\bar\alpha}}
-\frac{1-\sqrt{\alpha}}
{\sqrt{\kappa^2+\alpha\bar\alpha}}
\right].
\label{eq:app_Krem}
\end{equation}
For fixed $0<\alpha<1$, the leading $1/\rho$ terms cancel,
and the integrand falls as $1/\rho^3$ at large $\rho$. Thus, this integral is convergent and well-defined.

By combining the boundary terms and the remaining integral, the result is given by
\begin{align}
&g^2C_F\int_\alpha^1 d\beta\,
\bigl[F(\alpha,\beta,0)-F_{\rm sub}(\alpha,\beta,0)\bigr]
=
-\frac{g^2C_F}{2\pi^2\alpha}
\Bigg[
K_0\!\left(|\nu|\sqrt{\alpha\bar\alpha}\right)
+\mathcal K_{\rm rem}(\alpha,\nu)
+\ln\alpha+L_\nu
+\frac12\ln\frac{1-\sqrt\alpha}{1+\sqrt\alpha}
\Bigg],
\label{eq:app_finite_result}
\end{align}
where
\[
L_\nu=\ln|\nu|+\gamma_E,
\qquad
L_z=\ell_p+2L_\nu.
\]
The expression in Eq.~\eqref{eq:app_finite_result} is
integrable at $\alpha=0$ and requires no plus prescription.

To combine this result with the singular contribution,
it is useful to introduce
\begin{equation}
\mathcal R(\alpha,\nu)
=
K_0\!\left(|\nu|\sqrt{\alpha\bar\alpha}\right)
+\mathcal K_{\rm rem}(\alpha,\nu)+\ln\alpha.
\label{eq:app_R_def}
\end{equation}
For fixed nonzero $\nu$, the endpoint expansions are
\begin{align}
K_0\!\left(|\nu|\sqrt{\alpha\bar\alpha}\right)
&=
-\frac12\ln\alpha-\ln\frac{|\nu|}{2}-\gamma_E+o(1),
\nonumber\\
\mathcal K_{\rm rem}(\alpha,\nu)
&=
-\frac12\ln\alpha-\ln2+o(1).
\label{eq:app_endpoint_limits}
\end{align}
Their logarithmic singularities cancel in $\mathcal R$,
leaving
\begin{equation}
\mathcal R(0,\nu)=-L_\nu.
\label{eq:app_R_endpoint}
\end{equation}

For a function $f$ whose endpoint-subtracted quotient is
integrable, the definition in Eq.~\eqref{eq:app_plus_def}
implies
\begin{equation}
f(\alpha)\left[\frac1\alpha\right]_{+(0)}
=
\frac{f(\alpha)-f(0)}{\alpha}
+
f(0)\left[\frac1\alpha\right]_{+(0)}.
\label{eq:app_plus_product}
\end{equation}
Applying this identity to $\mathcal R$ gives
\begin{equation}
-\frac{4[\mathcal R(\alpha,\nu)+L_\nu]}{\alpha}
=
-4\mathcal R(\alpha,\nu)
\left[\frac1\alpha\right]_{+(0)}
-
4L_\nu\left[\frac1\alpha\right]_{+(0)}.
\label{eq:app_R_rearrangement}
\end{equation}
The last term combines with the $\ell_p$ term in
Eq.~\eqref{eq:app_endpoint_expanded} to produce $L_z$.
Meanwhile, the terms proportional to
$\ln[(1-\sqrt\alpha)/(1+\sqrt\alpha)]$ cancel.
No additional delta term is generated in this rearrangement.

The resulting expression for $a_3$ is
\begin{align}
a_3
={}&
\frac{g^2C_F}{8\pi^2}
\int_0^1d\alpha\,e^{i\bar\alpha\nu}
\Bigg\{
-2\left[\frac1\alpha\right]_{+(0)}
\left(\frac1{\epsilon_{\rm IR}}+L_z\right)
+
4\left[\frac{\ln\alpha}{\alpha}\right]_{+(0)}
-4\mathcal R(\alpha,\nu)
\left[\frac1\alpha\right]_{+(0)}
\notag\\
&\qquad\qquad
+
\delta(\alpha)
\left[
\frac1{\epsilon_{\rm IR}^2}
+\frac{\ell_p}{\epsilon_{\rm IR}}
+\frac12\ell_p^2
+\frac{5\pi^2}{12}
\right]
\Bigg\}.
\label{eq:app_a3_result}
\end{align}
Here $\mathcal R$ is multiplied by the plus function
$[1/\alpha]_{+(0)}$ and is not part of the puls function yet. %

\subsection{Combining real and virtual contributions}
\label{app:coord_combined}

The virtual contribution, arising from the external-leg
self-energy corrections associated with the second tensor
structure of the Coulomb-gauge propagator, is proportional
to the endpoint phase:
\begin{equation}
\mathcal I_2^{\rm vir}
=
-\frac{g^2C_F}{8\pi^2}e^{i\nu}
\left[
\frac{1}{\epsilon_{\rm IR}^2}
+
\frac{\ell_p}{\epsilon_{\rm IR}}
+
\frac{3}{\epsilon_{\rm UV}}
+
\frac{
6\,\ell_p^2
-7\pi^2
+144
+36\,\ell_p
}{12} -2
\left(
\frac{1}{\epsilon_{\rm UV}}-\frac{1}{\epsilon_{\rm IR}} 
\right)
\right],
\label{eq:app_I2_virtual}
\end{equation}
{which is identical to the Coulomb-gauge quark quasi-TMD matching kernel after subtracting the $1/\epsilon$ poles~\cite{Zhao:2023ptv}.}
The double pole cancels the corresponding delta-function contribution
in Eq.~\eqref{eq:app_a3_result}.

To combine the remaining local terms, we separate the
small-argument logarithm of $K_0$ by defining
\begin{equation}
\ell(\alpha,\nu)
=
\ln\left(
\frac{|\nu|\sqrt{\alpha\bar\alpha}\,e^{\gamma_E}}{2}
\right).
\label{eq:app_ell_def}
\end{equation}
The required rearrangements follow from
\begin{align}
\int_0^1d\alpha\,
\frac{3}{\sqrt\alpha}\ell(\alpha,\nu)
&=6L_\nu-12,
\nonumber\\
\bar\alpha\left[\frac1\alpha\right]_{+(0)}
&=
\left[\frac{\bar\alpha}{\alpha}\right]_{+(0)}
-\delta(\alpha).
\label{eq:app_local_rearrangement}
\end{align}
The first identity generates the delta-function contribution by placing the logarithmic function $\ell(\alpha,\nu)$ inside the plus function, while the second accounts for moving $\bar\alpha$
inside the plus brackets. Using $L_z=\ell_p+2L_\nu$, the remaining local logarithmic terms combine to reproduce $L_z$. %

Combining all three real terms $a_1+a_2+a_3$ and the virtual contribution with
the remaining ultraviolet pole subtracted in the
$\overline{\rm MS}$ scheme, we obtain
\begin{align}
\mathcal I_2 
={}&
2a_sC_F
\int_0^1d\alpha\,e^{i\bar\alpha\nu}
\Bigg\{
-2\left[\frac{\bar\alpha}{\alpha}\right]_{+(0)}
\left(\frac1{\epsilon_{\rm IR}}+L_z\right)
+
4\left[\frac{\ln\alpha}{\alpha}\right]_{+(0)}
-
\left[
\frac{3}{\sqrt\alpha}\ell(\alpha,\nu)
\right]_{+(0)}
\nonumber\\
&\qquad
+\frac{3}{\sqrt\alpha}
\left[
K_0\!\left(|\nu|\sqrt{\alpha\bar\alpha}\right)
+\ell(\alpha,\nu)
\right]
-
4\mathcal R(\alpha,\nu)
\left[\frac1\alpha\right]_{+(0)}
+
\delta(\alpha)(\pi^2-L_z)
\Bigg\}.
\label{eq:app_I2_final}
\end{align}
The infrared pole is retained in this matrix element and
is treated separately in the matching calculation.
All plus functions in Eq.~\eqref{eq:app_I2_final}
are defined at $\alpha=0$ and the change of variables
$u=1-\alpha$ moves the subtraction endpoint to $u=1$.

\section{\texorpdfstring{$z\to0$ and $p_z\to0$ limits}{z to 0 and pz to 0 limits}}
\label{app:limits}

In Sec.~\ref{sec:coordinate}, the ratio scheme is implemented by subtracting the zero-momentum matrix element at fixed $z$. To examine the zeroth moment of the momentum-space kernel, we
verify at one loop that the leading short-distance behavior of the spatial correlator as $z\to 0$ at fixed $p_z$ agrees with the zero-momentum matrix element. Although the intermediate contributions have different infrared pole structures in the two calculations, the infrared poles cancel after combining the ladder and quark self-energy contributions.

\subsection{Zero-momentum matrix element}

Here we compute the zero-momentum matrix element where the zero-momentum limit, $p_z\to0$, is taken before $\epsilon$-expansion in dimensional regularization.  This calculation provides a useful consistency check on the coordinate-space result. 

For the first structure of the gluon propagator, \(-g_{\mu\nu}\), the real (ladder) and virtual (self-energy) contributions in zero-momentum matrix element are given by
\begin{align}
    C_{0,1}^{\rm re}
    &=
    \frac{\alpha_s C_F}{2\pi}\frac{1}{2}
    \left(
        -\frac{1}{\epsilon_{\rm IR}}-L_z+1
    \right), \qquad
    C_{0,1}^{\rm vir}
    =
    -\frac{\alpha_s C_F}{2\pi}\frac{1}{2}
    \left(
        \frac{1}{\epsilon_{\rm UV}}
        -\frac{1}{\epsilon_{\rm IR}}
    \right).
\end{align}
and the combined result cancels the infrared poles,
\begin{align}
    C_{0,1}
    =
    \frac{\alpha_s C_F}{2\pi}\frac{1}{2}
    \left(
        -\frac{1}{\epsilon_{\rm UV}}-L_z+1
    \right).
\label{eq:C01_pz0}
\end{align}

Similarly, for the second structure of the gluon propagator, which is proportional to \((n\cdot k)(k_\mu n_\nu+k_\nu n_\mu)\), the real and virtual contributions in zero-momentum limit are given by,
\begin{align}
    C_{0,2}^{\rm re}\Big|_{p_z=0}
    =
    -\frac{\alpha_s C_F}{2\pi}
    \left(
        \frac{1}{\epsilon_{\rm IR}}+L_z
    \right),\qquad
    C_{0,2}^{\rm vir}\Big|_{p_z=0}
    =
    -\frac{\alpha_s C_F}{2\pi}
    \left(
        \frac{1}{\epsilon_{\rm UV}}
        -\frac{1}{\epsilon_{\rm IR}}
    \right).
\end{align}
The infrared poles cancel between the real and virtual pieces, and the zero-momentum matrix element therefore becomes
\begin{align}
    C_{0,2}\Big|_{p_z=0}
    =
    -\frac{\alpha_s C_F}{2\pi}
    \left(
        \frac{1}{\epsilon_{\rm UV}}+L_z
    \right)
\label{eq:C02_pz0}
\end{align}

Similarly, for the third structure \(k_\mu k_\nu\),
\begin{align}
    C_{0,3}^{\rm re}
    &=
    \frac{\alpha_s C_F}{2\pi}
    \left(
        \frac{1}{\epsilon_{\rm IR}}+L_z
    \right),\qquad 
    C_{0,3}^{\rm vir}
    =
    \frac{\alpha_s C_F}{2\pi}
    \left(
        \frac{1}{\epsilon_{\rm UV}}
        -\frac{1}{\epsilon_{\rm IR}}
    \right),
\end{align}
and hence
\begin{align}
    C_{0,3}
    =
    \frac{\alpha_s C_F}{2\pi}
    \left(
        \frac{1}{\epsilon_{\rm UV}}+L_z
    \right).
\label{eq:C03_pz0}
\end{align}

The second and the third structure of the gluon propagator cancel at zero-momentum, showing that the zero-momentum matrix element is given by the real and virtual contribution from the first structure $-g_{\mu\nu}$. The contributions from the second and third structures cancel,
so the sum of the three contributions is
\begin{align}
C_0^{(1)}(z^2)
&= C_{0,1}+C_{0,2}+C_{0,3}
= \frac{\alpha_s C_F}{2\pi}\,\frac{1}{2}
\left(
-\frac{1}{\epsilon_{\rm UV}}-L_z+1
\right).
\label{eq:zero_momentum_sum}
\end{align}
The same result is obtained from the coordinate-space matrix element in Eq.~\eqref{eq:coord_kernel_decomp} by first expanding in $\epsilon$, then taking $p_z\to 0$ and performing the parameter integrals. Thus, for the complete matrix element, the zero-momentum limit and the $\epsilon$ expansion give the same result in either order.

\subsection{Spatial correlator near \texorpdfstring{$z=0$}{z=0}}

We next examine the short-distance behavior $z\sim0$ of the finite-momentum quasi matrix element. For the bare matrix element, this limit is well-defined with the one-loop contribution vanishing by vector-current conservation. However, taking $z\to0$ after expanding in $\epsilon$ introduces singularities from the logarithmic term $L_z\sim\ln(\mu^2z^2)$ and the small-$z$ behavior of the Bessel functions. The local limit must therefore be taken in the complete expression to preserve the cancellation of these singularities. 

For the first and third structures of the gluon propagator $\mathcal{I}_1$ and $\mathcal{I}_3$, one can straightforwardly verify that the short-distance behavior gives the same result as the zero-momentum matrix element.

\begin{align}
    \mathcal{I}_{1}\Big|_{z\to0}
    =
    2a_sC_F\frac{1}{2}
    \left(
        -\frac{1}{\epsilon_{\rm UV}}-L_z+1
    \right), \qquad  \mathcal{I}_{3}\Big|_{z\to0}
    =2a_sC_F
    \left(
        \frac{1}{\epsilon_{\rm UV}}+L_z
    \right)
\label{eq:C01_z0}
\end{align}

The nontrivial comparison therefore concerns the second structure of the gluon propagator.  We now examine the near-zero $z$ behavior to see if it coincides with the zero-momentum matrix element.
With the same split used in Eq.~\eqref{eq:app_I2_decomposition},
\begin{align}
\mathcal{I}_{2}^{\rm ladder}=a_1+a_2+a_3 .
\end{align}

For the first two terms $a_1$ and $a_2$, the combined small-$z$ expansion gives
\begin{align}
a_1+a_2\big|_{z\rightarrow0}
=
2a_sC_F\,
3\left(
4-L_z+\ell_p
\right)
+4a_sC_F
\left(
\frac{1}{\epsilon_{\rm IR}}+L_z
\right),
\end{align}
while the third one $a_3$ gives
\begin{align}
a_3\big|_{z\rightarrow0}
=
2a_sC_F
\left[
\frac{1}{\epsilon_{\rm IR}^2}
+
\frac{\ell_p}{\epsilon_{\rm IR}}
+
\frac{6\,\ell_p^2-7\pi^2}{12}
\right].
\end{align}
where the infrared double pole comes from the soft-collinear region of the on-shell matrix element. On the other hand, the self-energy contribution is given by
\begin{align}
\mathcal{I}_{2}^{\rm self}\Big|_{z\to0}
=
-2a_sC_F
\left[
\frac{1}{\epsilon_{\rm IR}^2}
+
\frac{\ell_p}{\epsilon_{\rm IR}}
+
\frac{3}{\epsilon_{\rm UV}}
+
\frac{
6\,\ell_p^2
-7\pi^2
+144
+36\,\ell_p
}{12} -2
\left(
\frac{1}{\epsilon_{\rm UV}}-\frac{1}{\epsilon_{\rm IR}} 
\right)
\right].
\end{align}
Eventually, the double poles, single infrared poles, and all explicit \(\ell_p\) dependence cancel between the ladder and self-energy terms.  The result is
\begin{align}
\mathcal{I}_{2}\Big|_{z\to0}
=
-2a_sC_F
\left(
\frac{1}{\epsilon_{\rm UV}}+L_z
\right).
\label{eq:C02_z0}
\end{align}

Combining the contributions from the three structures of the gluon propagator, we obtain
\begin{align}
\left(\mathcal I_1+\mathcal I_2+\mathcal I_3\right)
\Big|_{z\to 0}
&=
2a_s C_F\,\frac{1}{2}
\left(
-\frac{1}{\epsilon_{\rm UV}}-L_z+1
\right)
= C_0^{(1)}(z^2).
\label{eq:short_distance_sum}
\end{align}

\subsection{Comparison}

This agreement is nontrivial, as the two approaches exhibit different infrared singularity structures {for each individual Feynman diagram}. The zero-momentum vertex correction contains only a single infrared pole, whereas the short-distance expansion at finite momentum develops overlapping soft-collinear divergences, giving rise to double poles. Nevertheless, upon including the self-energy contributions, both approaches yield identical ultraviolet poles and short-distance logarithmic behavior in coordinate space.

Upon combining the three contributions, the second and third terms cancel exactly.  After the \(\overline{\rm MS}\) subtraction of the remaining ultraviolet pole, one can find
\begin{equation}
\lim_{z\to0}
\widetilde h_\Gamma(zp_z,z^2\mu^2)
=
C_0(\mu^2z^2)
=
2a_sC_F\,\frac{1}{2}
\left(-L_z+1\right),
\label{eq:two_limits_equal}
\end{equation}
in agreement with Eq.~\eqref{eq:coord_cGamma} for \(\Gamma=\Gamma_t\).  For the other Dirac projections, \(-L_z/2+1/2\) is replaced by \(-B_{1,\Gamma}L_z+B_{2,\Gamma}\).

This agreement shows that, at one loop, the leading short-distance behavior is independent of the external momentum and is reproduced by the zero-momentum matrix element.

\bibliography{CG_mtch}

\end{document}